\documentclass[11pt]{article}
\usepackage[a4paper,margin=1in]{geometry}
\usepackage{amsmath,amssymb,amsthm,mathtools,bm}
\usepackage{booktabs,array}
\usepackage{enumitem}
\usepackage{microtype}
\usepackage{cite}
\usepackage{hyperref}
\usepackage{cleveref}
\usepackage{mathrsfs}
\usepackage{longtable}
\hypersetup{colorlinks=true,linkcolor=black,citecolor=black,urlcolor=black}
\setlist{nosep}
\setlist[enumerate]{label=\textup{(\roman*)}}
\newtheorem{theorem}{Theorem}[section]
\newtheorem{lemma}{Lemma}[section]
\newtheorem{proposition}{Proposition}[section]
\newtheorem{corollary}{Corollary}[section]
\theoremstyle{definition}
\newtheorem{definition}{Definition}[section]
\newtheorem{remark}{Remark}[section]
\newtheorem{example}{Example}[section]
\newcommand{\F}{\mathbb F}
\newcommand{\LCD}{\textup{LCD}}
\newcommand{\RTLCD}{\textup{RT-LCD}}
\newcommand{\NRTLCD}{\textup{NRT-LCD}}
\newcommand{\wt}{\operatorname{wt}}
\newcommand{\Type}{\operatorname{Type}_{\mathrm{RT}}}
\newcommand{\Hull}{\operatorname{Hull}_{R}}
\newcommand{\rank}{\operatorname{rank}}

\newcommand{\Sym}{\operatorname{Sym}}
\newcommand{\Alt}{\operatorname{Alt}}

\newcommand{\cP}{\mathcal P}
\newcommand{\cQ}{\mathcal Q}
\newcommand{\cM}{\mathcal M}

\newcommand{\cH}{\mathcal H}

\title{Counting Linear Codes with Prescribed Rosenbloom--Tsfasman Type and Hull Dimension}
\author{
Linhan Xiong$^{1}$,~Hongwei Liu$^{1}$\thanks{E-mail addresses:
xlh@mails.ccnu.edu.cn (L. Xiong), hwliu@ccnu.edu.cn (H. Liu).}
}
\date{
\small
$^{1}$School of Mathematics and Statistics,
Central China Normal University,\\
Wuhan 430079, China
}

\begin{document}
\maketitle

\begin{abstract}
In this paper, we determine the complete hull spectrum and exact number of linear
codes with prescribed RT type and hull dimension in the
Rosenbloom--Tsfasman metric over an arbitrary finite field, with hulls
defined using the reverse inner product.
The codes of each RT type form a single equivalence class with respect to
this metric. These results solve the hull-variation problem
within each class and give the multiplicity of each attainable hull
dimension, with the weight distribution fixed by the RT type.
By combining reflection reduction with a parametrization in which each admissible reverse Gram matrix arises from the same number of codes, we reduce code enumeration to counting matrices of prescribed rank.
As an application, we prove that every hull dimension attainable
by a linear code of length $n$ and dimension $k$ is realized by a
maximum distance separable code in this metric.
Consequently, the optimal minimum distance with prescribed hull
dimension is $n-k+1$.
We also enumerate these codes by hull dimension and study the
resulting asymptotic distribution.
\end{abstract}


\section{Introduction}\label{sec:introduction}

The Rosenbloom--Tsfasman (RT) metric provides a framework for error
patterns in which coordinate positions carry an intrinsic order.
Introduced by Rosenbloom and Tsfasman \cite{RT1997}, it and its array
extensions are motivated by reliable communication over parallel
channels.
More recent applications include fractional decoding of RT array
codes under restricted data access \cite{Santos2025Fractional} and
function-correcting RT codes for recovering prescribed functions
of transmitted information \cite{LiuLiuMesnager2026}.
Structural studies have established reverse duality and MacWilliams
identities \cite{DoughertySkriganov2002}. They have also characterized
the linear transformations that define RT equivalence and described
standard generator matrices for RT codes
\cite{Lee2003,OzenSiap2004,PanekFirerAlves2010}.
These developments motivate studying RT codes under additional
algebraic constraints while retaining their metric properties.

The hull of a linear code, introduced in the study of finite
projective planes \cite{AssmusKey1990}, is its intersection with
its dual relative to a chosen inner product.
The zero-hull and full-hull cases are linear complementary dual
(\LCD{}) codes and self-orthogonal codes, respectively.
Exact hull enumeration provides completeness checks for code
classifications and, after normalization, describes the proportions
of codes with prescribed hull dimensions.
Following Sendrier's work, explicit mass formulas and asymptotic
results have been developed for Euclidean hulls
\cite{Sendrier1997,LiShi2024,LiShiLing2025} and for Hermitian and
symplectic hulls \cite{LiShiLiLing2024}.
Xiong and Liu counted \LCD{} subcodes of arbitrary \LCD{} parent codes
\cite{XiongLiu2026}.
Xiong, Liu, and Lin subsequently obtained subcode counts with
prescribed dimension, Euclidean hull dimension, and type inside
arbitrary parent codes, together with containment counts and
asymptotic distributions \cite{XiongLiuLin2026}.
These results illustrate the value of refining hull enumeration
by additional structural constraints.

Chen~\cite{Chen2023} formulated the hull-variation problem under
metric-preserving equivalence transformations.
For Hamming-metric codes, Carlet et al.\ had already shown that
every linear code over $\F_q$ with $q>3$ is monomially equivalent
to a Euclidean \LCD{} code, and every linear code over $\F_{q^2}$
with $q>2$ is monomially equivalent to a Hermitian \LCD{} code
\cite{Carlet2018}.
In the symplectic setting, Li and Zhu constructed hull-reducing
monomial transformations for symplectic self-dual codes when
$q\ge3$ \cite{LiZhu2024Symplectic}.
Abdukhalikov, Gupta, and Ho further studied equivalence preserving
the symplectic distance, characterized the minimum hull dimension
in an equivalence class, and determined the attainable hull
dimensions for symplectic self-orthogonal codes
\cite{AbdukhalikovGuptaHo2026}.
For vector rank-metric codes, Ho and Johnsen proved that every
such code is equivalent to an \LCD{} code over any finite field
\cite{HoJohnsen2026}.
These studies lead to two questions within a metric-equivalence
class: which hull dimensions are attainable, and how many codes
realize each one?

We consider these questions for the RT metric, using
the reverse inner product
$
\langle\mathbf x,\mathbf y\rangle_R
=\sum_{i=1}^{n}x_i y_{n+1-i}
$
and the corresponding reverse hull
$\Hull(\mathcal C)=\mathcal C\cap\mathcal C^{\perp_R}$.
The \emph{RT type} of an $[n,k]_q$ linear code $\mathcal C$
is the set $D=\{d_1<\cdots<d_k\}$ of RT weights attained
by its nonzero codewords.
Earlier work includes self-dual RT codes and RT-MDS self-dual
constructions \cite{MarkaSelvarajGnanasudha2017}, the reverse \LCD{}
property of codes with reflection-stable RT type
\cite[Theorem~3.1]{GopinadhMarka2025Conjugate}, and \NRTLCD{} codes
and their MDS constructions \cite{XuXuDu2022,Santos2023LCD}.
Two $[n,k]_q$ linear codes belong to the same RT equivalence class
if and only if they have the same RT type $D=\{d_1<\cdots<d_k\}$.
The type $D$ also determines their complete RT weight distribution.
We note that the hull dimensions attainable within an RT equivalence
class are exactly those attained by codes of the corresponding RT type
(see Proposition~\ref{cor:orbit-spectrum}).
Determining the exact hull distribution within that type further
gives the multiplicity of each attainable dimension while
preserving the entire RT weight distribution.

Motivated by this correspondence, we establish an explicit
mass formula for the number $N_D(\ell)$ of type-$D$ codes
with prescribed reverse-hull dimension $\ell$.
The key tools are the reflection reduction
(Theorem~\ref{thm:reflectionreduction}) and the uniform
realization of admissible reverse Gram matrices
(Proposition~\ref{prop:gram-surj}), which together lead to
the exact counting formula in Theorem~\ref{thm:mainmass}.
We further characterize the complete hull spectrum of
each RT type (Theorem~\ref{thm:unpaired-spectrum}).
These results provide a complete solution to the
reverse-hull variation problem under RT equivalence,
including the exact multiplicity of each hull dimension.

As an application, we show that every attainable
reverse-hull dimension of an $[n,k]_q$ linear code
can be realized by an RT-MDS code
(Theorem~\ref{thm:optimal-prescribed-hull}).
Thus, prescribing the hull dimension does not affect
the optimal minimum RT distance:
\[
d_{\mathrm{RT}}^{\,\ell}(n,k)=n-k+1
\]
for every attainable $\ell$.

We also investigate the asymptotic hull distributions
of RT-MDS codes as both the dimension and codimension
tend to infinity (Theorem~\ref{thm:mdsasymp}).
Finally, Table~\ref{tab:binary-rt-mds-hulls}
presents the complete hull distributions of binary
RT-MDS codes of lengths at most $10$.

The remainder of the paper is organized as follows.
Section~\ref{sec:preliminaries} introduces the RT metric,
reverse duality, RT equivalence, and the required matrix
enumeration results.
Section~\ref{sec:fixed-types} develops reflection reduction
and Gram-matrix realization, then derives the exact hull
counts and complete hull spectra for every RT type.
Section~\ref{sec:mds-app} studies optimal minimum RT distance
with prescribed hull dimension and the asymptotic hull
distributions of RT-MDS codes and related types.
Section~\ref{sec:conclusion} concludes the paper.

\section{Preliminaries}\label{sec:preliminaries}
In this section, we introduce notation and basic properties used in this paper. 

Let $\F_q$ be the finite field of order $q$, where $q=p^e$, $p$ is prime, and $e\ge1$ is an integer. For a positive integer $n$, let $\F_q^n$ be the vector space of
dimension $n$ over $\F_q$.
For nonnegative integers $a$ and $b$, let $\F_q^{a\times b}$ denote
the vector space of all $a\times b$ matrices over $\F_q$. For vectors $\boldsymbol{\alpha}_1,\ldots,\boldsymbol{\alpha}_k$
over $\F_q$, let
$\langle \boldsymbol{\alpha}_1,\ldots,\boldsymbol{\alpha}_k\rangle$
denote their linear span over $\F_q$.

An $[n,k]_q$ linear code $\mathcal C$ is a
$k$-dimensional subspace of $\F_q^n$.
A matrix $G\in\F_q^{k\times n}$ is called
a generator matrix of $\mathcal C$ if its rows
span $\mathcal C$.

For a finite set $S$, write $|S|$ for its cardinality.
Let $[n]=\{1,2,\ldots,n\}$.  For a matrix $A$, let $A_{ij}$ denote its $(i,j)$-entry.  If $A$ is square, we write $\det(A)$ for its determinant.
We write $O_{a\times b}$ for the zero matrix, $I_a$ for the identity
matrix, and $\operatorname{GL}_a(q)$ for the group of invertible
$a\times a$ matrices over $\F_q$.
Empty matrices and empty sums have their usual meanings.

\subsection{RT Metric, Types, and Reverse Duality}\label{subsec:rt-preliminaries}

For $\mathbf{x}=(x_1,\ldots,x_n)\in\F_q^n$, define RT weight by
\[
\wt_{\mathrm{RT}}(\mathbf{x})=
\begin{cases}
0, & \mathbf{x}=\mathbf{0},\\
\max\{i:x_i\ne0\}, & \mathbf{x}\ne\mathbf{0}.
\end{cases}
\]
The RT distance is defined by
\[
d_{\mathrm{RT}}(\mathbf{x},\mathbf{y})
=\wt_{\mathrm{RT}}(\mathbf{x}-\mathbf{y}).
\]
The minimum RT distance of a nonzero linear code
$\mathcal C$ is
\[
d_{\mathrm{RT}}(\mathcal C)
=\min\{\wt_{\mathrm{RT}}(\mathbf{x}):
\mathbf{x}\in\mathcal C\setminus\{\mathbf{0}\}\}.
\]
An $[n,k,d]_q$ linear code is an $[n,k]_q$
linear code with minimum RT distance $d$.
For $1\le k\le n$, the Singleton bound in the RT metric
\cite[Corollary~1.2]{DoughertySkriganov2002MDS} gives
\[
d_{\mathrm{RT}}(\mathcal C)\le n-k+1.
\]
A code attaining this bound is called a
\emph{maximum distance separable code in the RT metric},
or an \emph{RT-MDS code}.

Let $F_0=\{\mathbf0\}$ and
$F_t=\langle\mathbf{e}_1,\ldots,\mathbf{e}_t\rangle$ for $1\le t\le n$,
where $\mathbf{e}_i\in\F_q^n$ denotes the
$i$-th standard basis row vector. Then, for $0\le t\le n$,
\[
\mathbf{x}\in F_t
\iff \wt_{\mathrm{RT}}(\mathbf{x})\le t.
\]

Let $\mathcal{C}\le \F_q^n$ be a $k$-dimensional code. For $D\subseteq[n]$, put
\[
\nu_s(D)=|D\cap[s]|,\qquad 0\le s\le n,
\]
where $[0]=\varnothing$. There is a unique set $D=\{d_1<\cdots<d_k\}\subseteq[n]$ such that
\[
\dim(\mathcal{C}\cap F_s)=\nu_s(D),\qquad 0\le s\le n.
\]
We call $D$ the \emph{RT type} of $\mathcal{C}$ and write $\Type(\mathcal{C})=D$.
The elements of $D$ are precisely the nonzero RT weights that occur in
$\mathcal C$. Indeed, the number of codewords of weight $t\ge1$ is
$q^{\nu_t(D)}-q^{\nu_{t-1}(D)}$. In particular, the number of codewords of
weight $d_i$ is $q^i-q^{i-1}$.

The function $\nu_s(D)$ is nondecreasing in $s$, with $\nu_0(D)=0$ and $\nu_n(D)=k$. For $1\le s\le n$, its increment $\nu_s(D)-\nu_{s-1}(D)$ is $1$ if $s\in D$ and $0$ otherwise. Moreover,
\[
\nu_{d_i}(D)=i,\qquad
 d_i\le s\ \Longleftrightarrow\ i\le\nu_s(D),\qquad 1\le i\le k.
\]
Consequently, whenever $\nu_s(D)>0$,
\[
d_{\nu_s(D)}=\max(D\cap[s])\le s,
\]
with equality if and only if $s\in D$. When $\nu_s(D)=0$, the set $D\cap[s]$ is empty and $d_{\nu_s(D)}$ is undefined.

 By elementary row reduction (cf.~\cite{OzenSiap2004}), every $k$-dimensional linear code $\mathcal{C}\le \F_q^n$ with type $D$ has a \emph{unique} right-reduced standard generator matrix
\begin{equation*}
G_D=
\begin{pmatrix}
\mathbf{g}_1\\ \vdots\\ \mathbf{g}_k
\end{pmatrix},
\qquad
\mathbf{g}_i=\mathbf{e}_{d_i}+\sum_{\substack{a<d_i\\a\notin D}}x_{i,a}\mathbf{e}_a.
\end{equation*}
  The free variables $x_{i,a}$ are exactly those in positions $(i,a)$ with $a<d_i$ and $a\notin D$.  The number of such free variables is
\begin{equation}\label{eq:lambda}
\lambda(D)=\sum_{i=1}^k(d_i-i)
=\sum_{d\in D}d-\frac{k(k+1)}2.
\end{equation}
Hence the fixed-type count is
\begin{equation*}
\bigl|\{\mathcal{C}\le\F_q^n:\Type(\mathcal{C})=D\}\bigr|=q^{\lambda(D)}.
\end{equation*}
Since the $\lambda(D)$ free entries of the unique
right-reduced standard generator matrix can be chosen
independently from $\F_q$, the formula follows.

Let $J_n$ denote the $n\times n$ reverse identity matrix
\[
J_n=
\begin{pmatrix}
0 & 0 & \cdots & 0 & 1\\
0 & 0 & \cdots & 1 & 0\\
\vdots & \vdots & & \vdots & \vdots\\
0 & 1 & \cdots & 0 & 0\\
1 & 0 & \cdots & 0 & 0
\end{pmatrix},
\]
with ones on the anti-diagonal and zeros elsewhere.
Define the reverse inner product
\begin{equation*}
\langle \mathbf{x},\mathbf{y}\rangle_R=\mathbf{x}J_n\mathbf{y}^{\mathsf T}
=\sum_{i=1}^n x_i y_{n+1-i}.
\end{equation*}

 The corresponding reverse dual and reverse hull are
\[
\mathcal{C}^{\perp_R}=\{\mathbf{x}\in\F_q^n:\langle \mathbf{x},\mathbf{c}\rangle_R=0\ \forall \mathbf{c}\in \mathcal{C}\},
\qquad
\Hull(\mathcal{C})=\mathcal{C}\cap \mathcal{C}^{\perp_R}.
\]
We write $\mathcal V\perp_R\mathcal W$ for the direct sum of
subspaces $\mathcal V$ and $\mathcal W$ that are mutually orthogonal
with respect to the reverse inner product.
We call $\mathcal{C}$ \RTLCD{} if $\Hull(\mathcal{C})=\{\mathbf0\}$.  For the Euclidean inner product, the hull dimension is determined by the rank of the corresponding Gram matrix \cite[Proposition~3.1]{GuendaJitmanGulliver2018}. The same argument applies verbatim to the reverse inner product, yielding the following identity.
\begin{lemma}\label{lem:gramcriterion}
If $G$ is a generator matrix of $\mathcal{C}$, then
\begin{equation*}
\dim\Hull(\mathcal{C})=k-\rank(GJ_nG^{\mathsf T}).
\end{equation*}
\end{lemma}
Throughout, put $N=n+1$.
Let $\sigma:[n]\to[n]$ denote the coordinate
reflection defined by $\sigma(i)=n+1-i$.
For $D\subseteq[n]$, write
$\sigma(D)=\{\sigma(d):d\in D\}$.
By the definition of the reverse inner product,
for any $\mathbf{x},\mathbf{y}\in\F_q^n$, we have
\[
\langle\mathbf{x},\mathbf{y}\rangle_R
\begin{cases}
=0, & \text{if }
\wt_{\mathrm{RT}}(\mathbf{x})+\wt_{\mathrm{RT}}(\mathbf{y})<n+1,\\
\ne 0, & \text{if }
\wt_{\mathrm{RT}}(\mathbf{x})+\wt_{\mathrm{RT}}(\mathbf{y})=n+1.
\end{cases}
\]

The following dual-type formula is known in the language of standard information sets; see \cite[Theorem~2]{MarkaSelvarajGnanasudha2017}.  We include a short proof in a form that will be convenient later.

\begin{proposition}[{\cite[Theorem~2]{MarkaSelvarajGnanasudha2017}}]\label{prop:dualtype}
If $\Type(\mathcal{C})=D$, then
$
\Type(\mathcal{C}^{\perp_R})=[n]\setminus\sigma(D).
$
\end{proposition}

\begin{proof}

Notice that $t\in D$ if and only if $\dim(\mathcal{C}\cap F_t)-\dim(\mathcal{C}\cap F_{t-1})=1$.

Since $(\mathcal{C}^{\perp_R}\cap F_t)^{\perp_R}=\mathcal{C}+F_{n-t}$, it follows that
\[
\dim(\mathcal{C}^{\perp_R}\cap F_t)
=n-\dim(\mathcal{C}+F_{n-t})
=t-k+\dim(\mathcal{C}\cap F_{n-t}).
\]
Thus $t\in D$ if and only if $\dim(\mathcal{C}^{\perp_R}\cap F_{N-t})-\dim(\mathcal{C}^{\perp_R}\cap F_{N-t-1})=0$, which is equivalent to $N-t\notin \Type(\mathcal{C}^{\perp_R})$.
\end{proof}

For a type $D$ of cardinality $k$ and an integer $\ell$, write
\begin{equation*}
N_D(\ell)
=\Bigl|\bigl\{\mathcal{C}\le\F_q^n:
\Type(\mathcal{C})=D,\ \dim\Hull(\mathcal{C})=\ell\bigr\}\Bigr|.
\end{equation*}

For any RT type $D$, its hull spectrum is
\[
\cH(D)=\{\dim\Hull(\mathcal C):\Type(\mathcal C)=D\}.
\]
We write $h_{\max}(D)=\max\cH(D)$.

\subsection{RT Equivalence and Hull Spectra}\label{subsec:rt-equivalence}

\begin{definition}
Two linear codes $\mathcal C,\mathcal C'\le\F_q^n$
are called \emph{RT-equivalent} if there exists an
$\F_q$-linear automorphism $T:\F_q^n\to\F_q^n$
such that $T(\mathcal C)=\mathcal C'$ and
\[
d_{\mathrm{RT}}(T(\mathbf x),T(\mathbf y))
=d_{\mathrm{RT}}(\mathbf x,\mathbf y)
\qquad\text{for all }\mathbf x,\mathbf y\in\F_q^n.
\]
\end{definition}

\begin{proposition}[{\cite{Lee2003}}]
\label{prop:rt-isometry-group}
Under the row-vector convention, two linear codes
$\mathcal C,\mathcal C'\le\F_q^n$ are RT-equivalent if and only if
$\mathcal C'=\mathcal C A$ for some $A\in\mathcal G_{\mathrm{RT}}$, where
\[
\mathcal G_{\mathrm{RT}}
:=\{B\in\operatorname{GL}_n(q): B\text{ is lower triangular}\}.
\]
Equivalently, a matrix $A\in\operatorname{GL}_n(q)$ belongs to
$\mathcal G_{\mathrm{RT}}$ if and only if $F_tA=F_t$ for every
$0\le t\le n$.
\end{proposition}

Consequently, $\mathcal C$ and $\mathcal C'$ are
RT-equivalent if and only if
$\mathcal C'=\mathcal CA$ for some
$A\in\mathcal G_{\mathrm{RT}}$.
The RT equivalence class of $\mathcal C$ is therefore
$\{\mathcal CA:A\in\mathcal G_{\mathrm{RT}}\}$.

\begin{proposition}\label{cor:orbit-spectrum}
If $\Type(\mathcal{C})=D$, then
\[
\{\dim\Hull(\mathcal{C}A):A\in\mathcal G_{\mathrm{RT}}\}
=
\cH(D).
\]
\end{proposition}

\begin{proof}
Two codes are RT-equivalent if and only if they have the same RT type
\cite{PanekFirerAlves2010}. Hence
\[
\{\mathcal C A:A\in\mathcal G_{\mathrm{RT}}\}
=\{\mathcal C':\Type(\mathcal C')=D\}.
\]
Taking reverse-hull dimensions gives the assertion.
\end{proof}
Proposition \ref{cor:orbit-spectrum} shows that the hull spectrum under
RT equivalence is completely determined by the RT type.
Thus, the hull-variation problem reduces to determining
the attainable hull dimensions within each RT type.
\subsection{Matrix Enumeration over Finite Fields}\label{sec:matrix-enumeration}

In this subsection, we recall the rank enumeration
formulas for symmetric and alternating matrices
over $\F_q$.
A matrix $A\in\F_q^{m\times m}$ is called
\emph{symmetric} if $A^{\mathsf T}=A$, and
\emph{alternating} if $A^{\mathsf T}=-A$ and all its
diagonal entries are zero.
We denote by $\Sym_m(\F_q)$ and
$\Alt_m(\F_q)$ the sets of all $m\times m$
symmetric and alternating matrices over $\F_q$,
respectively.
Throughout, an empty product is understood to be $1$.

\begin{lemma}[{\cite[Theorem~2]{MacWilliams1969}}]
\label{lem:symrank}
For $m\ge 0$, define
\[
T_m^S(s)
=\bigl|\{Y\in\Sym_m(\F_q):\rank Y=s\}\bigr|.
\]
Then, for every prime power $q$ and $0\le s\le m$,
\begin{equation*}
T_m^S(s)
=
\left(
\prod_{i=1}^{\lfloor s/2\rfloor}
\frac{q^{2i}}{q^{2i}-1}
\right)
\left(
\prod_{i=0}^{s-1}(q^{m-i}-1)
\right).
\end{equation*}
\end{lemma}

\begin{lemma}[{\cite[Theorem~3]{MacWilliams1969}}]
\label{lem:altrank}
For $m\ge 0$, define
\[
T_m^A(s)
=\bigl|\{Y\in\Alt_m(\F_q):\rank Y=s\}\bigr|.
\]
If $q$ is a power of $2$, then, for $0\le 2j\le m$,
\begin{equation*}
T_m^A(2j)
=
\left(
\prod_{i=1}^{j}
\frac{q^{2i-2}}{q^{2i}-1}
\right)
\left(
\prod_{i=0}^{2j-1}(q^{m-i}-1)
\right),
\qquad
T_m^A(2j+1)=0.
\end{equation*}
\end{lemma}

For each integer $m\ge0$, the dimensions over $\F_q$
of the spaces $\Sym_m(\F_q)$ and $\Alt_m(\F_q)$
are, respectively,
\begin{equation*}
d_S(m)=\frac{m(m+1)}{2},
\qquad
d_A(m)=\frac{m(m-1)}{2}.
\end{equation*}

\section{Hull Spectra and Exact Enumeration for Fixed RT Types}
\label{sec:fixed-types}\label{sec:special-types}\label{sec:general-types}
In this section, we determine the hull dimension distribution of linear codes of any prescribed RT type. We first reduce the enumeration problem for an arbitrary RT type to that for its reflection-unpaired part. We then derive the counting formula in the reflection-unpaired case and use this reduction to recover the distribution for the original type.

\subsection{Reflection Reduction}
\label{subsec:reflection-reconstruction}

For a type $D$, define
\begin{equation*}
I(D)=D\cap\sigma(D),\qquad U(D)=D\setminus I(D).
\end{equation*}
We write $I=I(D)$, $U=U(D)$, and $r=|U|$. Then
\[
\sigma(I)=I,\qquad
U\cap\sigma(U)=\varnothing,\qquad
I\cup U=D.
\]

In this subsection, we show that both the hull spectrum
and the hull dimension distribution of a general type $D$
can be reduced to those of its reflection-unpaired part $U$.

For completeness, we include a short proof of the following result.

\begin{lemma}[{\cite[Theorem~3.1]{GopinadhMarka2025Conjugate}}]
\label{lem:reflection-nondeg}
Let $\mathcal C\le\F_q^n$ be a linear code
with reflection-stable RT type $I=\sigma(I)$.
Then $\mathcal C$ is \RTLCD{}, that is,
$
\mathcal C\cap\mathcal C^{\perp_R}=\{\mathbf 0\}.
$
Equivalently,
$
\F_q^n=\mathcal C\oplus\mathcal C^{\perp_R}.
$
\end{lemma}

\begin{proof}
Let $I=\{d_1<\cdots<d_k\}$ and let $G$ be the
right-reduced standard generator matrix of $\mathcal C$.
Since $I=\sigma(I)$, we have
$d_i+d_{k+1-i}=n+1$ for every $1\le i\le k$.
It follows that
\[
(GJ_nG^{\mathsf T})_{ij}
=
\begin{cases}
0, & i+j<k+1,\\
1, & i+j=k+1.
\end{cases}
\]
Thus $GJ_nG^{\mathsf T}$ is nonsingular,
and hence $\Hull(\mathcal C)=\{\mathbf 0\}$.
\end{proof}

\begin{corollary}\label{cor:stablealllcd}
If $D=\sigma(D)$, then every type-$D$ code is \RTLCD{} and
\[
N_D(0)=q^{\lambda(D)}=q^{k(n-k)/2}.
\]
\end{corollary}

\begin{proof}
The \RTLCD{} assertion follows from
Lemma~\ref{lem:reflection-nondeg}.
Since $D=\sigma(D)$, one has
$\sum_{d\in D}d=k(n+1)/2$,
so formula \eqref{eq:lambda} gives
$\lambda(D)=\sum_{d\in D}d-k(k+1)/2
=k(n-k)/2$. This completes the proof.
\end{proof}

The next two results describe orthogonal projection onto
a code of reflection-stable type.
Let $\mathcal C\le\F_q^n$ be an \RTLCD{} code.
Since
$
\F_q^n=\mathcal C\perp_R\mathcal C^{\perp_R},
$
every $\mathbf x\in\F_q^n$ admits a unique
orthogonal decomposition
\[
\mathbf x=\mathbf v+\mathbf w,
\qquad
\mathbf v\in\mathcal C,\quad
\mathbf w\in\mathcal C^{\perp_R}.
\]
We denote the corresponding orthogonal projections
by $\pi_{\mathcal C}$ and
$\pi_{\mathcal C^{\perp_R}}$.

\begin{lemma}\label{lem:projection}
Let $\mathcal V\le\F_q^n$ be a code of
reflection-stable type $I=\sigma(I)$.
Then, for every $\mathbf x\in\F_q^n$,
\begin{equation*}
\wt_{\mathrm{RT}}(\mathbf x)
=
\max\left\{
\wt_{\mathrm{RT}}(\pi_{\mathcal V}(\mathbf x)),
\wt_{\mathrm{RT}}(\pi_{\mathcal V^{\perp_R}}(\mathbf x))
\right\}.
\end{equation*}
\end{lemma}

\begin{proof}
By Lemma~\ref{lem:reflection-nondeg},
$\mathcal V$ is \RTLCD{}.
Moreover, Proposition~\ref{prop:dualtype} gives
\[
\Type(\mathcal V^{\perp_R})
=[n]\setminus\sigma(I)
=[n]\setminus I.
\]
Thus
$
\Type(\mathcal V)\cap
\Type(\mathcal V^{\perp_R})=\varnothing.
$
Write $\mathbf v=\pi_{\mathcal V}(\mathbf x)$ and
$\mathbf w=\pi_{\mathcal V^{\perp_R}}(\mathbf x)$.
If both components are nonzero, their RT weights
are distinct. Hence
\[
\wt_{\mathrm{RT}}(\mathbf x)
=
\max\{\wt_{\mathrm{RT}}(\mathbf v),
      \wt_{\mathrm{RT}}(\mathbf w)\}.
\]
The equality also holds when either component is zero.
\end{proof}

\begin{corollary}\label{cor:projection-triangular}
Let $\mathcal V\le\F_q^n$ be a code of
reflection-stable type $I=\sigma(I)$,
and let $G$ be a generator matrix of $\mathcal V$.
Then the orthogonal projection
$\pi_{\mathcal V}:\F_q^n\to\mathcal V$
is given by
\begin{equation}\label{eq:orthogonal-projection}
\pi_{\mathcal V}(\mathbf x)
=\mathbf xB_{\mathcal V},
\qquad
B_{\mathcal V}
=
J_nG^{\mathsf T}
(GJ_nG^{\mathsf T})^{-1}G.
\end{equation}
Moreover, $B_{\mathcal V}$ is lower triangular
and $B_{\mathcal V}^2=B_{\mathcal V}$, and its diagonal entries satisfy
\[
(B_{\mathcal V})_{ii}
=
\begin{cases}
1,&i\in I,\\
0,&i\notin I.
\end{cases}
\]
\end{corollary}

\begin{proof}
By Lemma~\ref{lem:reflection-nondeg},
$\mathcal V$ is \RTLCD{}, so
$A=GJ_nG^{\mathsf T}$ is nonsingular.
For any $\mathbf x\in\F_q^n$, write
$\pi_{\mathcal V}(\mathbf x)=\mathbf uG$.
The condition
$\mathbf x-\mathbf uG\in\mathcal V^{\perp_R}$
gives
$
(\mathbf x-\mathbf uG)J_nG^{\mathsf T}=0,
$
and hence
$
\mathbf u
=\mathbf xJ_nG^{\mathsf T}A^{-1}.
$
This proves \eqref{eq:orthogonal-projection}.

By Lemma~\ref{lem:projection},
$\wt_{\mathrm{RT}}(\pi_{\mathcal V}(\mathbf x))\le
\wt_{\mathrm{RT}}(\mathbf x)$, so
$\pi_{\mathcal V}(F_t)\subseteq F_t$
for every $0\le t\le n$.
Since $\pi_{\mathcal V}(\mathbf x)
=\mathbf xB_{\mathcal V}$,
the matrix $B_{\mathcal V}$ is lower triangular.
Moreover, $\pi_{\mathcal V}^2=\pi_{\mathcal V}$,
so $B_{\mathcal V}^2=B_{\mathcal V}$.

Finally, fix $1\le i\le n$.
If $i\in I$, there exists $\mathbf v=(v_1,\ldots,v_i,0,\ldots,0)\in\mathcal V$
with $v_i\neq0$.
Since $\pi_{\mathcal V}(\mathbf v)=\mathbf v$
and $B_{\mathcal V}$ is lower triangular,
$
v_i(B_{\mathcal V})_{ii}=v_i\ne0.
$
Thus $(B_{\mathcal V})_{ii}=1$.

If $i\notin I$, then
$i\in\Type(\mathcal V^{\perp_R})$.
There exists $\mathbf w=(w_1,\ldots,w_i,0,\ldots,0)\in\mathcal V^{\perp_R}$
with $w_i\neq0$. But $\pi_{\mathcal V}(\mathbf w)=0$, so
$w_i(B_{\mathcal V})_{ii}=0.$
Thus $(B_{\mathcal V})_{ii}=0$. This completes the proof.
\end{proof}

\begin{remark}
By Lemma~\ref{lem:projection},
$\wt_{\mathrm{RT}}(\pi_{\mathcal V}(\mathbf x))\le
\wt_{\mathrm{RT}}(\mathbf x)$, so
$\pi_{\mathcal V}(F_t)\subseteq F_t$
for every $0\le t\le n$.  Consequently,
\begin{equation*}
F_t=(\mathcal V\cap F_t)
\oplus(\mathcal V^{\perp_R}\cap F_t),
\qquad 0\le t\le n.
\end{equation*}

Moreover, if $\mathcal V\le\mathcal C$, then
\begin{equation}\label{eq:flag-decomp}
\mathcal C\cap F_t
=
(\mathcal V\cap F_t)
\oplus
\bigl((\mathcal C\cap\mathcal V^{\perp_R})
\cap F_t\bigr).
\end{equation}
\end{remark}
The next theorem shows that the hull spectrum of a general type $D$ is determined by that of its reflection-unpaired part $U(D)$.

\begin{theorem}\label{thm:reflectionreduction}
Let $D\subseteq[n]$, and write
$I=I(D)$ and $U=U(D)$.
Then the following statements hold.

\begin{enumerate}
\item
Let $\mathcal{C}\le\F_q^n$ be a code of type $D$,
and let $\mathcal{V}\le\mathcal{C}$ be any
subcode with
$
\Type(\mathcal{V})=I.
$
Then $\mathcal{V}$ is \RTLCD{}.
Moreover, if
$
\widetilde{\mathcal{C}}
=\mathcal{C}\cap\mathcal{V}^{\perp_R},
$
then
$
\mathcal{C}
=\mathcal{V}\perp_R\widetilde{\mathcal{C}}$,
$\Type(\widetilde{\mathcal{C}})=U$, and
$\Hull(\mathcal{C})
=\Hull(\widetilde{\mathcal{C}}).$

\item
Conversely, let
$\widetilde{\mathcal{C}}\le\F_q^n$
be any code of type $U$.
Then there exists a type-$I$ \RTLCD{} code
$
\mathcal{V}
\le\widetilde{\mathcal{C}}^{\perp_R}
$
such that
$
\mathcal{C}
:=\mathcal{V}\perp_R\widetilde{\mathcal{C}}
$
has type $D$ and satisfies
$
\Hull(\mathcal{C})
=\Hull(\widetilde{\mathcal{C}}).
$
\end{enumerate}

Consequently,
$
\cH(D)=\cH(U).
$
\end{theorem}

\begin{proof}
We first prove Part~\textup{(i)}.
Let $\mathcal V\le\mathcal C$ have type $I$,
and put
$\widetilde{\mathcal C}
=\mathcal C\cap\mathcal V^{\perp_R}$.
Such a subcode $\mathcal V$ exists by selecting
the standard generator rows $\mathbf g_i$
with $d_i\in I$.
By Lemma~\ref{lem:reflection-nondeg},
$\mathcal V$ is \RTLCD{}.
Hence
$
\F_q^n
=\mathcal V\perp_R\mathcal V^{\perp_R}.
$
Since $\mathcal V\le\mathcal C$,
\[
\mathcal C=\mathcal C\cap (\mathcal V\perp_R\mathcal V^{\perp_R})
=\mathcal V\perp_R\widetilde{\mathcal C}.
\]
Thus $\Hull(\mathcal C)
=\Hull(\widetilde{\mathcal C}).$
By \eqref{eq:flag-decomp}, for every $t$, $\mathcal C\cap F_t
=
(\mathcal V\cap F_t)
\oplus
\bigl(\widetilde{\mathcal C}
\cap F_t\bigr)$,
so
\[
\dim(\widetilde{\mathcal C}\cap F_t)
=
\nu_t(D)-\nu_t(I)
=
\nu_t(U).
\]
Therefore
$\Type(\widetilde{\mathcal C})=U$.

Now, we prove Part~\textup{(ii)}.
Let $\Type(\widetilde{\mathcal C})=U$.
Since $I=\sigma(I)$ and
$I\cap U=\varnothing$,
Proposition~\ref{prop:dualtype} gives
\[
I\subseteq[n]\setminus\sigma(U)
=
\Type(\widetilde{\mathcal C}^{\perp_R}).
\]
Let $\mathcal V$ be the span of the rows
$\mathbf g_i$ of the right-reduced standard
generator matrix of $\widetilde{\mathcal C}^{\perp_R}$
for which $d_i\in I$.
Then $\Type(\mathcal V)=I$, and
Lemma~\ref{lem:reflection-nondeg}
shows that $\mathcal V$ is \RTLCD{}.
Let $\mathcal C=\mathcal V\perp_R\widetilde{\mathcal C}$.
Since $\mathcal V$ is \RTLCD{} and
$\mathcal V\le\widetilde{\mathcal C}^{\perp_R}$, we have
$\Hull(\mathcal C)=\Hull(\widetilde{\mathcal C})$.
As $I\cap U=\varnothing$, nonzero vectors from the two summands
have distinct RT weights, so their highest nonzero coordinates
cannot cancel. Hence
\[
\Type(\mathcal C)=I\cup U=D.
\]

The two implications establish
$\cH(D)=\cH(U)$.
This completes the proof.
\end{proof}

The preceding theorem reduces the hull spectrum
of a general type $D$ to that of $U(D)$.
To obtain a corresponding reduction for the
hull dimension distribution, we refine the
construction by marking a type-$I$ subcode.

For a general type $D$, write
$I=I(D)$ and $U=U(D)$.
For fixed $\ell$, define
\[
\begin{aligned}
\cP_D(\ell)
&=\bigl\{(\mathcal C,\mathcal{V}):
   \Type(\mathcal C)=D,
   \dim\Hull(\mathcal C)=\ell,
   \mathcal{V}\le\mathcal C,\ \Type(\mathcal{V})=I\bigr\},\\
\cQ_U(\ell)
&=\bigl\{(\widetilde{\mathcal C},\mathcal{V}):
   \Type(\widetilde{\mathcal C})=U,
   \dim\Hull(\widetilde{\mathcal C})=\ell,
   \mathcal{V}\le\widetilde{\mathcal C}^{\perp_R},\
   \Type(\mathcal{V})=I\bigr\}.
\end{aligned}
\]

\begin{corollary}
\label{lem:marked-bijection}
Let $D\subseteq[n]$, and write
$I=I(D)$ and $U=U(D)$.
For every $\ell$, the map
\[
\Psi:\cP_D(\ell)\longrightarrow\cQ_U(\ell),
\qquad
(\mathcal C,\mathcal V)
\longmapsto
(\mathcal C\cap\mathcal V^{\perp_R},\mathcal V)
\]
is a bijection, with inverse
\[
\Psi^{-1}(\widetilde{\mathcal C},\mathcal V)
=
(\mathcal V\perp_R\widetilde{\mathcal C},\mathcal V).
\]
\end{corollary}

\begin{proof}
By Theorem~\ref{thm:reflectionreduction}\textup{(i)},
$\Psi$ is well defined.

To prove injectivity, suppose
$
\Psi(\mathcal C_1,\mathcal V_1)
=
\Psi(\mathcal C_2,\mathcal V_2).
$
Then $\mathcal V_1=\mathcal V_2=\mathcal V$ and
$
\mathcal C_1\cap\mathcal V^{\perp_R}
=
\mathcal C_2\cap\mathcal V^{\perp_R}.
$
By Theorem~\ref{thm:reflectionreduction}\textup{(i)},
\[
\mathcal C_i
=
\mathcal V\perp_R
(\mathcal C_i\cap\mathcal V^{\perp_R}),
\qquad i=1,2.
\]
Hence $\mathcal C_1=\mathcal C_2$, proving injectivity.

To prove surjectivity, take any
$(\widetilde{\mathcal C},\mathcal V)
\in\cQ_U(\ell)$.
Since $\Type(\mathcal V)=I=\sigma(I)$,
Lemma~\ref{lem:reflection-nondeg} shows that
$\mathcal V$ is \RTLCD{}.
Moreover,
$\mathcal V\le\widetilde{\mathcal C}^{\perp_R}$.
Set
$
\mathcal C
=\mathcal V\perp_R\widetilde{\mathcal C}.
$
Since $\widetilde{\mathcal C}\le\mathcal V^{\perp_R}$ and
$\mathcal V$ is \RTLCD{}, the sum is direct and
\[
\mathcal C\cap\mathcal V^{\perp_R}=\widetilde{\mathcal C},
\qquad
\Hull(\mathcal C)=\Hull(\widetilde{\mathcal C}).
\]
Equation~\eqref{eq:flag-decomp} gives
$\Type(\mathcal C)=I\cup U=D$.
Thus $(\mathcal C,\mathcal V)\in\cP_D(\ell)$ and
$\Psi(\mathcal C,\mathcal V)=(\widetilde{\mathcal C},\mathcal V)$.
This proves surjectivity.

Thus $\Psi$ is a bijection, and the
construction above gives the stated inverse.
\end{proof}

We now count the marked pairs in two ways.
Together with the total number of codes of
a fixed RT type, the preceding bijection
gives the following counting reduction.

\begin{theorem}
\label{thm:countreduce}
Let $D\subseteq[n]$ have cardinality $k$, and put
$U=U(D)$ and $r=|U|$. For every integer $\ell$,
\begin{equation}\label{eq:countreduce}
N_D(\ell)
=q^{\lambda(D)-\lambda(U)}N_U(\ell).
\end{equation}
Moreover,
\begin{equation}\label{eq:lambda-diff}
\lambda(D)-\lambda(U)
=\frac{(k-r)(n-k-r)}2.
\end{equation}
\end{theorem}

\begin{proof}
Let $I=I(D)$, $U=U(D)$, and $r=|U|$.
If $E$ is a type for which type-$I$
subcodes can occur, let
\[
a_{E,I}
=\bigl|\{\mathcal V\le\mathcal C:\Type(\mathcal V)=I\}\bigr|,
\]
where $\mathcal C$ is any fixed type-$E$ code.
Two type-$E$ codes are RT-equivalent. A transformation realizing
this equivalence induces a bijection between their type-$I$ subcodes
because RT equivalence preserves type. Hence $a_{E,I}$ is independent
of the chosen parent code.

By counting the marked pairs in
$\cP_D(\ell)$, we have
\[
|\cP_D(\ell)|
=a_{D,I}N_D(\ell).
\]
On the other hand,
Proposition~\ref{prop:dualtype} gives
$
\Type(\widetilde{\mathcal C}^{\perp_R})
=U^{\perp_R}:=[n]\setminus\sigma(U),
$
and hence
\[
|\cQ_U(\ell)|
=a_{U^{\perp_R},I}N_U(\ell).
\]
By Corollary~\ref{lem:marked-bijection}, $|\cQ_U(\ell)|=|\cP_D(\ell)|$. Hence
\[
a_{D,I}N_D(\ell)
=a_{U^{\perp_R},I}N_U(\ell).
\]
By Theorem~\ref{thm:reflectionreduction}, all hull dimensions
in both families are at most $r$.
Since the subcode counts are independent of $\ell$, summing gives
\[
\begin{aligned}
\sum_{\ell=0}^{r}a_{D,I}N_D(\ell)
&=a_{D,I}q^{\lambda(D)},\\
\sum_{\ell=0}^{r}a_{U^{\perp_R},I}N_U(\ell)
&=a_{U^{\perp_R},I}q^{\lambda(U)}.
\end{aligned}
\]
Moreover, $a_{D,I}>0$, since the rows $\mathbf g_i$
of the right-reduced standard generator matrix
with $d_i\in I$ span a type-$I$ subcode.
Therefore,
\[
\frac{a_{U^{\perp_R},I}}{a_{D,I}}
=q^{\lambda(D)-\lambda(U)},
\]
which proves \eqref{eq:countreduce}.

It remains to establish \eqref{eq:lambda-diff}.
Since $I=D\setminus U$ is reflection-stable,
\[
\sum_{i\in I}i
=\frac{|I|(n+1)}2
=\frac{(k-r)(n+1)}2.
\]
Substituting this into \eqref{eq:lambda} yields
\[
\begin{aligned}
\lambda(D)-\lambda(U)
&=\sum_{i\in I}i
-\frac{k(k+1)-r(r+1)}2\\
&=\frac{(k-r)(n-k-r)}2,
\end{aligned}
\]
as required.
\end{proof}

The following corollary is immediate.
\begin{corollary}\label{cor:sameU}
Let $D,D'\subseteq[n]$ have the same cardinality $k$ and satisfy
$U(D)=U(D')$. Put $r=|U(D)|$. Then, for every $0\le\ell\le r$,
\[
N_D(\ell)=N_{D'}(\ell).
\]
\end{corollary}

Thus, the hull dimension distribution of an arbitrary RT type is completely determined by that of its reflection-unpaired part, up to an explicit multiplicative factor. It therefore suffices to establish the rank distribution of the associated Gram matrices for reflection-unpaired types.
\subsection{Gram-Matrix Realization for Reflection-Unpaired Types}\label{subsec:gram-realization}
Throughout this subsection, let
$U=\{u_1<\cdots<u_r\}\subseteq[n]$ be reflection-unpaired,
that is, $U\cap\sigma(U)=\varnothing$.

We use $S$ and $A$ for the symmetric and alternating matrix classes,
respectively, and set
\[
\eta=
\begin{cases}
A, & \text{if $q$ and $n$ are both even},\\
S, & \text{otherwise}.
\end{cases}
\]
For $m\ge 0$, let $d_\eta(m)$ denote the dimension over $\F_q$
of the space of $m\times m$ matrices in class $\eta$, and let
$T_m^\eta(s)$ denote the number of matrices of rank $s$ in that space.
In particular, $T_m^\eta(s)=0$ if $s<0$ or $s>m$, and also if
$\eta=A$ and $s$ is odd.
The formulas for these quantities are given in
Section~\ref{sec:matrix-enumeration}.

Define
\[
\cM_U=
\bigl\{M\in\F_q^{r\times r} :
\text{$M$ is in class $\eta$ and } M_{ij}=0
\text{ whenever }u_i+u_j<N\bigr\}.
\]
For every type-$U$ standard generator matrix $G$, its Gram matrix
$GJ_nG^{\mathsf T}$ belongs to $\cM_U$. We will show that each
$M\in\cM_U$ is realized by the same number of such matrices $G$.
By the uniqueness of the standard generator matrix and
Lemma~\ref{lem:gramcriterion}, counting type-$U$ codes with
reverse-hull dimension $\ell$ thus reduces to counting matrices
in $\cM_U$ of rank $r-\ell$.

Since $U$ is reflection-unpaired, there is a unique
$h\in\{0,\ldots,r\}$ such that
\[
2u_{r-h}<N<2u_{r-h+1},
\]
where $u_0=0$ and $u_{r+1}=n+1$. Define
\[
U^-=\{u_1<\cdots<u_{r-h}\},
\qquad
U^+=\{u_{r-h+1}<\cdots<u_r\}.
\]
\begin{lemma}\label{lem:unpaired-block-dimension}
Let $f(U)$ be the dimension of $\cM_U$ over $\F_q$. Then
\begin{equation*}
f(U)=\sum_{j=1}^h c_j+d_\eta(h),
\end{equation*}
where
$
c_j=r-h-\nu_{n-u_{r-h+j}}(U),
\qquad 1\le j\le h.
$
\end{lemma}

\begin{proof}
Since $u_i+u_j<N$ whenever $i,j\le r-h$,
every $M\in\cM_U$ has the block form
\[
M=
\begin{pmatrix}
O_{(r-h)\times(r-h)}&X\\
X^{\mathsf T}&Y
\end{pmatrix},
\]
where $X\in\F_q^{(r-h)\times h}$ and
$Y$ is an $h\times h$ matrix.

For $u,v\in U^+$, we have $u+v>N$.
Hence $Y$ is unrestricted within its matrix class:
$Y\in\Sym_h(\F_q)$ if $\eta=S$, and
$Y\in\Alt_h(\F_q)$ if $\eta=A$.
Thus $Y$ contributes $d_\eta(h)$ independent parameters.

For each $1\le j\le h$, the number of allowed
positions in column $j$ of $X$ is
\[
\begin{aligned}
\bigl|\{1\le i\le r-h:u_i+u_{r-h+j}>N\}\bigr|
&=r-h-\nu_{N-u_{r-h+j}}(U)\\
&=r-h-\nu_{n-u_{r-h+j}}(U)\\
&=c_j.
\end{aligned}
\]
The second equality follows from
$N-u_{r-h+j}\notin U$, since $U$ is
reflection-unpaired.
Therefore, $X$ contributes $\sum_{j=1}^h c_j$
independent parameters.

Since $X$ and $Y$ can be chosen independently,
\[
f(U)=\sum_{j=1}^h c_j+d_\eta(h),
\]
as claimed.
\end{proof}

We next determine the rank distribution of $\cM_U$.
For each reflection-unpaired type $U\subseteq[n]$,
every $M\in\cM_U$ has the block form
\[
M=
\begin{pmatrix}
O_{(r-h)\times(r-h)} & X\\
X^{\mathsf T} & Y
\end{pmatrix},
\]
where $X\in\F_q^{(r-h)\times h}$ has a prescribed
zero pattern and $Y$ belongs to the matrix class
$\eta$.
The rank distribution of matrices with the zero
pattern of $X$ is known. We recall this result
below and then use it to determine the rank
distribution of $\cM_U$.

Let $X=(x_{ij})\in\F_q^{m\times n}$, where $m,n$
are nonnegative integers.
For fixed integers
$0\le c_1\le\cdots\le c_n\le m$,
suppose that
\[
x_{ij}=0\qquad\text{whenever }i\le m-c_j.
\]
We call $c_j$ the \emph{height} of the $j$-th column 
and denote by $P_a(c_1,\ldots,c_n;q)$
the number of such matrices over $\F_q$
of rank $a$.

\begin{lemma}[{\cite[Theorem~7.1(2)]{GluesingRavagnani2020}}]
\label{zero-column-counting}
For $0\le a\le\min\{m,n\}$, we have
\begin{equation}\label{eq:FerrersExplicit}
P_a(c_1,\ldots,c_n;q)
=
\sum_{\substack{
1\le j_1<\cdots<j_a\le n\\
c_{j_s}\ge s\ (1\le s\le a)}}
q^{an-\sum_{s=1}^a j_s}
\prod_{s=1}^a
\bigl(q^{c_{j_s}-s+1}-1\bigr).
\end{equation}
For $a=0$, the sum consists of the empty tuple
and equals $1$; in particular,
$P_0(\varnothing;q)=1$.
For $a<0$ or $a>\min\{m,n\}$,
we have $P_a(c_1,\ldots,c_n;q)=0$.
\end{lemma}

\begin{remark}\label{rem:maximum-rank}
Formula~\eqref{eq:FerrersExplicit} also determines
the maximum possible rank.
For an integer $0\le a\le\min\{m,n\}$, every summand is
strictly positive. Hence $P_a(c_1,\ldots,c_n;q)>0$
if and only if there exists an index tuple
\[
1\le j_1<\cdots<j_a\le n,
\qquad c_{j_s}\ge s\quad(1\le s\le a).
\]

For any such tuple, since $j_s<j_{s+1}<\cdots<j_a\leq n$, we have
$j_s\le n-a+s.$
Thus
$
c_{n-a+s}\ge c_{j_s}\ge s$
for $1\le s\le a$.
Conversely, if these inequalities hold, choosing
$j_s=n-a+s$ gives an admissible index tuple.
Thus the summation index set is nonempty if and only if
$c_{n-a+s}\ge s$ for $1\le s\le a.$

Set $c_0=0$. Writing $j=n-a+s$, the inequalities
$c_{n-a+s}\ge s$ for $1\le s\le a$ are equivalent to
\[
a\le n-j+c_j,\qquad n-a+1\le j\le n.
\]
For $0\le j\le n-a$, the same inequality holds
automatically, since $n-j\ge a$ and $c_j\ge0$.
Therefore,
\[
P_a(c_1,\ldots,c_n;q)>0
\quad\Longleftrightarrow\quad
a\le\min_{0\le j\le n}(n-j+c_j).
\]
Consequently, the maximum possible rank is
\begin{equation*}
\mu=\min_{0\le j\le n}(n-j+c_j),
\end{equation*}
and every integer $0\le a\le\mu$ is attainable.
\end{remark}

\begin{example}
Consider the $2\times4$ matrices
\[
\begin{pmatrix}
0&0&0&w\\
0&x&y&z
\end{pmatrix},
\qquad x,y,z,w\in\F_q.
\]
The column heights are
$(c_1,c_2,c_3,c_4)=(0,1,1,2)$.
For $a=2$, the conditions
\[
1\le j_1<j_2\le4,
\qquad c_{j_1}\ge1,\quad c_{j_2}\ge2
\]
hold precisely for $(j_1,j_2)=(2,4)$ and $(3,4)$.
Hence Lemma~\ref{zero-column-counting} gives
\[
\begin{aligned}
P_2(0,1,1,2;q)
&=q^{8-(2+4)}(q-1)^2
  +q^{8-(3+4)}(q-1)^2\\
&=q^2(q-1)^2+q(q-1)^2\\
&=q(q-1)(q^2-1).
\end{aligned}
\]
Indeed, such a matrix has rank $2$ if and only if
$w\ne0$ and $(x,y)\ne(0,0)$, while $z$ is arbitrary.
This gives $q(q-1)(q^2-1)$ matrices, in agreement
with the formula.
\end{example}

\begin{proposition}\label{prop:MU-rank-count}
For $0\le\rho\le r$, define
\[
W_\rho(\cM_U)
=\bigl|\{M\in\cM_U:\rank M=\rho\}\bigr|.
\]
Then
\begin{equation}\label{eq:Wrho}
W_\rho(\cM_U)
=
\sum_{a=0}^{\min\{r-h,h,\lfloor\rho/2\rfloor\}}
P_a(c_1,\ldots,c_h;q)
q^{d_\eta(h)-d_\eta(h-a)}
T_{h-a}^\eta(\rho-2a),
\end{equation}
where $c_j=r-h-\nu_{n-u_{r-h+j}}(U)$ for $1\le j\le h$.
\end{proposition}

\begin{proof}
Every $M\in\cM_U$ has the block form
\[
M=
\begin{pmatrix}
O_{(r-h)\times(r-h)}&X\\
X^{\mathsf T}&Y
\end{pmatrix},
\]
where $X\in\F_q^{(r-h)\times h}$ has the prescribed
support and $Y$ belongs to $\Sym_h(\F_q)$
or $\Alt_h(\F_q)$ according to $\eta$.

Fix an allowed matrix $X$ of rank $a$.
Choose $P\in\operatorname{GL}_{r-h}(q)$ and
$Q\in\operatorname{GL}_h(q)$ such that
\[
PXQ^{\mathsf T}
=
\begin{pmatrix}
I_a&O\\
O&O
\end{pmatrix}.
\]
Fix this choice of $P,Q$, independently of $Y$.

The map
\[
Y\longmapsto\widetilde Y:=QYQ^{\mathsf T}
\]
is a bijection on $\Sym_h(\F_q)$ and,
separately, on $\Alt_h(\F_q)$.
Write
\[
\widetilde Y=
\begin{pmatrix}
Y_{11}&Y_{12}\\
Y_{12}^{\mathsf T}&Y_{22}
\end{pmatrix},
\]
where $Y_{11}$ and $Y_{22}$ have orders
$a$ and $h-a$, respectively,
and belong to the same matrix class as $Y$.

The block congruence gives
\[
\begin{pmatrix}P&O\\O&Q\end{pmatrix}
M
\begin{pmatrix}P^{\mathsf T}&O\\O&Q^{\mathsf T}\end{pmatrix}=
\begin{pmatrix}
O&O&I_a&O\\
O&O&O&O\\
I_a&O&Y_{11}&Y_{12}\\
O&O&Y_{12}^{\mathsf T}&Y_{22}
\end{pmatrix}.
\]
Elementary operations using the first $a$ rows and columns
eliminate $Y_{11}$, $Y_{12}$, and $Y_{12}^{\mathsf T}$.
The two identity blocks contribute rank $2a$, and the final block
contributes $\rank Y_{22}$. Hence
\begin{equation}\label{eq:block-rank}
\rank M=2a+\rank Y_{22}.
\end{equation}

Thus $\rank M=\rho$ if and only if
$\rank Y_{22}=\rho-2a$.
There are
\[
T_{h-a}^\eta(\rho-2a)
\]
choices for $Y_{22}$.
For each such choice, $Y_{11}$ is arbitrary
within its matrix class, while
$Y_{12}\in\F_q^{a\times(h-a)}$ is arbitrary.
Hence the number of possible $\widetilde Y$ is
\[
q^{d_\eta(a)+a(h-a)}
T_{h-a}^\eta(\rho-2a).
\]
Since
\[
d_\eta(a)+a(h-a)
=d_\eta(h)-d_\eta(h-a),
\]
and $Y\mapsto\widetilde Y$ is bijective,
the same count holds for $Y$.

Finally, the support condition on $X$ implies
that its $j$-th column has exactly
\[
c_j=r-h-\nu_{n-u_{r-h+j}}(U)
\]
allowed positions, occupying the last $c_j$ rows.
Since $u_{r-h+1}<\cdots<u_r$, we have
\[
0\le c_1\le\cdots\le c_h\le r-h.
\]
Thus, by Lemma~\ref{zero-column-counting},
there are $P_a(c_1,\ldots,c_h;q)$
allowed matrices $X$ of rank $a$.

Summing over all possible values of $a$
gives \eqref{eq:Wrho}.
\end{proof}

Next, we will show that for each $M\in\cM_U$, the number of type-$U$ standard generator matrices $G$ satisfying $GJ_nG^{\mathsf T}=M$ is the same.

For a type-$U$ standard generator $G=(g_{j,a})$, the free positions are
\[
\Lambda_U=\{(j,a):1\le j\le r,\ 1\le a<u_j,\ a\notin U\}.
\]

Define the subset
\[
\begin{aligned}
\mathcal Z_U
={}&\bigl\{(j,N-u_i):1\le i<j\le r,\ u_i+u_j>N\bigr\}\\
&{}\cup
\begin{cases}
\bigl\{(j,N-u_j):1\le j\le r,\ 2u_j>N\bigr\},
& \text{if }q\text{ is odd},\\[1mm]
\bigl\{(j,N/2):1\le j\le r,\ 2u_j>N\bigr\},
& \text{if }q\text{ is even and }n\text{ is odd},\\[1mm]
\varnothing,
& \text{if }q\text{ and }n\text{ are both even}.
\end{cases}
\end{aligned}
\]
Each selected position lies in $\Lambda_U$ because
its column index is less than $u_j$ and is outside $U$. The off-diagonal pairs allowed
in $\cM_U$ give distinct positions $(j,N-u_i)$ with $i<j$. When
$\eta=S$, the allowed diagonal entries give one further position each.
These positions are distinct from the off-diagonal ones
since the elements of $\sigma(U)$ are distinct and
$N/2\notin\sigma(U)$ when $n$ is odd.
Thus $|\mathcal Z_U|=f(U)$. Putting
$\mathcal P_U=\Lambda_U\setminus\mathcal Z_U$, we have
$
|\mathcal P_U|=\lambda(U)-f(U).
$

Let $E_U$ have $j$-th row $\mathbf e_{u_j}$. For a standard generator matrix, split its free entries according to $\mathcal Z_U$ and $\mathcal P_U$ and write
\begin{equation}\label{eq:generator-split}
G=E_U+G_Z+G_P,
\end{equation}
where $G_Z$ and $G_P$ are zero outside $\mathcal Z_U$ and $\mathcal P_U$, respectively. 
Since $U\cap\sigma(U)=\varnothing$, we also have $E_UJ_nE_U^{\mathsf T}=O_{r\times r}$.
The following lemma is immediate from the support of the standard generator matrix.
\begin{lemma}\label{lem:gram-support}
Let $H\in\F_q^{r\times n}$ have $j$-th row supported in $[u_j]$. Then $HJ_nH^{\mathsf T}\in\cM_U$.
\end{lemma}

\begin{lemma}\label{lem:selected-gram-realization}
For every $M\in\cM_U$, there is a unique matrix $G_Z$ supported in $\mathcal Z_U$ such that
\[
(E_U+G_Z)J_n(E_U+G_Z)^{\mathsf T}=M.
\]
\end{lemma}

\begin{proof}
Write $G_Z=(z_{j,a})$ and $M=(m_{ij})$.
Since $E_UJ_nE_U^{\mathsf T}=0$, we have
\[
((E_U+G_Z)J_n(E_U+G_Z)^{\mathsf T})_{ij}
=
z_{j,N-u_i}+z_{i,N-u_j}
+\sum_{a=1}^{n}z_{i,a}z_{j,N-a}.
\]

We first examine the last sum using the prescribed support
$\operatorname{supp}(G_Z)\subseteq\mathcal Z_U$.
If $z_{i,a}\ne0$ and $a\neq N/2$, then
$a=N-u_s$ for some $u_s\in U$.
Thus $N-a=u_s\in U$, and
$z_{j,N-a}=z_{j,u_s}=0$, since all columns of $G_Z$ indexed by $U$ are zero. Hence every noncentral product in the sum vanishes.
The central column is selected only when $q$ is even and
$n$ is odd. Consequently,
\[
\sum_{a=1}^{n}z_{i,a}z_{j,N-a}
=
\begin{cases}
z_{i,c}z_{j,c},
& \text{if }q\text{ is even and }n\text{ is odd},\\
 0, &\text{otherwise},
\end{cases}
\]
where $c=N/2$ in the first case.

Moreover, if $i<j$, then $(i,N-u_j)\notin\mathcal Z_U$,
so $z_{i,N-u_j}=0$. If $i=j$, then $z_{j,N-u_i}+z_{i,N-u_j}=2z_{j,N-u_j}$. 
Let $A_Z\in\Sym_r(\F_q)$ have zero diagonal and entries
$(A_Z)_{ij}=(A_Z)_{ji}=z_{j,N-u_i}$ for $1\le i<j\le r$.
In the case where $q$ is even and $n$ is odd, put
$\mathbf z_c=(z_{1,c},\ldots,z_{r,c})$. Then
\[
(E_U+G_Z)J_n(E_U+G_Z)^{\mathsf T}
=
\begin{cases}
A_Z+2\operatorname{diag}
  (z_{1,N-u_1},\ldots,z_{r,N-u_r}),
& \text{if }q\text{ is odd},\\[1mm]
A_Z+\mathbf z_c^{\mathsf T}\mathbf z_c,
& \text{if }q\text{ is even and }n\text{ is odd},\\[1mm]
A_Z,
& \text{if }q\text{ and }n\text{ are both even}.
\end{cases}
\]

Suppose first that $q$ is odd.
Comparing the diagonal entries with those of $M$ gives
\begin{equation*}
m_{jj}=2z_{j,N-u_j},\qquad 2u_j>N.
\end{equation*}
Comparing the off-diagonal entries then determines
$G_Z$ uniquely as
\[
z_{j,a}
=
\begin{cases}
m_{jj}/2,
& \text{if }a=N-u_j,\ 2u_j>N,\\
m_{ij},
& \text{if }a=N-u_i,\ i<j,\ u_i+u_j>N,\\
0,
& \text{otherwise}.
\end{cases}
\]
These values uniquely determine $G_Z$ and match all entries
allowed by the support of $\cM_U$.
All other entries vanish automatically, so
$(E_U+G_Z)J_n(E_U+G_Z)^{\mathsf T}=M$.

Now suppose that $q$ is even and $n$ is odd.
The diagonal equations are
\begin{equation*}
m_{jj}=z_{j,c}^{\,2},\qquad 1\le j\le r.
\end{equation*}
Squaring is a bijection of $\F_q$, so these equations
uniquely determine
$
z_{j,c}=m_{jj}^{\,q/2}.
$
If $2u_j<N$, then $m_{jj}=0$ and hence $z_{j,c}=0$,
as required by the support condition.
The off-diagonal equations are
\[
m_{ij}=z_{j,N-u_i}+z_{i,c}z_{j,c},
\qquad i<j,\quad u_i+u_j>N.
\]
Thus every entry of $G_Z$ is uniquely determined by
\[
z_{j,a}
=
\begin{cases}
z_{j,c},
& \text{if }a=c,\ 2u_j>N,\\
m_{ij}-z_{i,c}z_{j,c},
& \text{if }a=N-u_i,\ i<j,\ u_i+u_j>N,\\
0,
& \text{otherwise}.
\end{cases}
\]
When $u_i+u_j<N$, at least one of $u_i,u_j$ is less
than $c$, so $z_{i,c} z_{j,c}=0$.
This proves existence and uniqueness in the symmetric cases.

If $q$ and $n$ are both even, the argument is analogous:
the diagonal is zero, and the same off-diagonal assignment
$z_{j,N-u_i}=m_{ij}$ uniquely realizes $M$.
We omit the repeated details.
\end{proof}
\begin{lemma}\label{lem:free-selected-orthogonality}
For every $G_Z$ and $G_P$ supported in
$\mathcal Z_U$ and $\mathcal P_U$, respectively,
the following hold:
\[
G_PJ_nG_Z^{\mathsf T}=0,
\qquad
G_ZJ_nG_P^{\mathsf T}=0.
\]
\end{lemma}

\begin{proof}
Write $G_Z=(z_{j,a})$ and $G_P=(p_{j,a})$.
For any $i,j$, we have
\[
(G_PJ_nG_Z^{\mathsf T})_{ij}
=
\sum_{a=1}^{n}p_{i,N-a}z_{j,a}.
\]
Since $\mathcal P_U\subseteq\Lambda_U$,
all columns of $G_P$ indexed by $U$ are zero.

By the definition of $\mathcal Z_U$, if $z_{j,a}\ne0$
and $a\ne N/2$, then $a=N-u_s$ for some
$u_s\in U$. Consequently,
\[
p_{i,N-a}z_{j,a}
=
p_{i,u_s}z_{j,N-u_s}=0,
\]
since all columns of $G_P$ indexed by $U$ are zero.
Thus all noncentral summands vanish.

The central column of $G_Z$ can contribute only when $q$ is even
and $n$ is odd.
Put $c=N/2$. We claim that $p_{i,c}=0$
for every $i$. Indeed, if $u_i>c$, then
$(i,c)\in\mathcal Z_U$, so
$(i,c)\notin\mathcal P_U$.
If $u_i\le c$, then $(i,c)\notin\Lambda_U$,
and hence $(i,c)\notin\mathcal P_U$.
Therefore the central summand also vanishes, giving
\[
G_PJ_nG_Z^{\mathsf T}=0.
\]
Since $J_n^{\mathsf T}=J_n$, we also have
\[
G_ZJ_nG_P^{\mathsf T}
=(G_PJ_nG_Z^{\mathsf T})^{\mathsf T}=0.
\]

\end{proof}

The preceding lemmas yield the following proposition.
\begin{proposition}\label{prop:gram-surj}
For every $M\in\cM_U$, exactly $q^{\lambda(U)-f(U)}$ type-$U$
codes have a standard generator matrix $G$ satisfying
$GJ_nG^{\mathsf T}=M$.
\end{proposition}

\begin{proof}
Fix $M\in\cM_U$ and any assignment to the entries of $G_P$. By Lemma~\ref{lem:gram-support},
\[
Q_P:=(E_U+G_P)J_n(E_U+G_P)^{\mathsf T}\in\cM_U.
\]
Using $E_UJ_nE_U^{\mathsf T}=0$ and Lemma~\ref{lem:free-selected-orthogonality}, expansion of \eqref{eq:generator-split} gives
\[
GJ_nG^{\mathsf T}
=(E_U+G_Z)J_n(E_U+G_Z)^{\mathsf T}+Q_P.
\]
Lemma~\ref{lem:selected-gram-realization} therefore gives a unique $G_Z$ realizing $M-Q_P$. Thus the Gram map is surjective, and every $M$ has exactly $q^{|\mathcal P_U|}=q^{\lambda(U)-f(U)}$ preimages. Since every linear code has a unique standard generator matrix, the proposition follows.
\end{proof}

\begin{remark}
\label{rem:prescribed-hull-construction}
The preceding results also provide a construction of
codes with prescribed RT type $D$ and attainable
hull dimension $\ell$.
By Remark~\ref{rem:maximum-rank} and the proof of
Proposition~\ref{prop:MU-rank-count},
one can construct a matrix $M\in\cM_U$ of rank
$r-\ell$, where $U=U(D)$ and $r=|U|$.
The proof of Proposition~\ref{prop:gram-surj}
then provides a type-$U$ standard generator matrix
$G$ satisfying $GJ_nG^{\mathsf T}=M$.
Finally, Theorem~\ref{thm:reflectionreduction}\textup{(ii)}
extends the resulting type-$U$ code to a type-$D$
code with the same hull dimension.

Moreover, these constructions can be used to
enumerate all codes with the prescribed RT type
and hull dimension, possibly with repetitions.
\end{remark}

\subsection{Enumeration and Hull Spectra for Fixed RT Types}\label{subsec:ferrers-blocks}\label{sec:counting}
\begin{theorem}
\label{thm:mainmass}\label{thm:formulaC}
Let $D=\{d_1<\cdots<d_k\}\subseteq[n]$, and put
$U=U(D)=\{u_1<\cdots<u_r\}$ and $h=|U^+|$.
If $\ell<0$ or $\ell>r$, then $N_D(\ell)=0$.
For $0\le\ell\le r$,
\begin{equation}\label{eq:mainmass1}
N_D(\ell)
=
q^{\lambda(D)-\sum_{j=1}^h c_j}
\Biggl(
\sum_{a=0}^{\min\{r-h,h,\lfloor(r-\ell)/2\rfloor\}}
P_a(c_1,\ldots,c_h;q)\,
q^{-d_\eta(h-a)}
T_{h-a}^\eta(r-\ell-2a)
\Biggr).
\end{equation}
Here
$
c_j=r-h-\nu_{n-u_{r-h+j}}(U),\quad 1\le j\le h
$, and $\eta$ is as defined above.
$T_b^\eta(s)$ and $P_a(c_1,\ldots,c_h;q)$ are given explicitly in Lemmas~\ref{lem:symrank}, \ref{lem:altrank}, and
\ref{zero-column-counting}.
\end{theorem}
\begin{proof}
For $\ell<0$, there is no code with hull dimension $\ell$.
For $\ell>r$, Theorem~\ref{thm:reflectionreduction} gives
$N_D(\ell)=0$ because the reduced code has dimension $r$.
For $0\le\ell\le r$, combining Theorem~\ref{thm:countreduce} with
Proposition~\ref{prop:gram-surj} gives
\[
N_D(\ell)
=q^{\lambda(D)-\lambda(U)}N_U(\ell)
=q^{\lambda(D)-f(U)}W_{r-\ell}(\cM_U).
\]
Proposition~\ref{prop:MU-rank-count} now gives
\[
W_{r-\ell}(\cM_U)
=
\sum_{a=0}^{\min\{r-h,h,\lfloor(r-\ell)/2\rfloor\}}
P_a(c_1,\ldots,c_h;q)\,
q^{d_\eta(h)-d_\eta(h-a)}
T_{h-a}^\eta(r-\ell-2a).
\]
By Lemma~\ref{lem:unpaired-block-dimension},
\[
f(U)=\sum_{j=1}^h c_j+d_\eta(h).
\]
Consequently,
\[
q^{\lambda(D)-f(U)}
q^{d_\eta(h)-d_\eta(h-a)}
=
q^{\lambda(D)-\sum_{j=1}^h c_j}
q^{-d_\eta(h-a)}.
\]
Substituting into the expression for $N_D(\ell)$
and taking the factor
$q^{\lambda(D)-\sum_{j=1}^h c_j}$
outside the sum yields \eqref{eq:mainmass1}.
\end{proof}

\begin{remark}\label{rem:total-reverse-hull-count}
Fix $n$, $k$, and $\ell$. Since every $[n,k]_q$ linear code has a
unique RT type, summing the counts in Theorem~\ref{thm:mainmass}
over all $k$-subsets of $[n]$ gives
\[
\sum_{\substack{D\subseteq[n]\\ |D|=k}}N_D(\ell)
=
\Bigl|\bigl\{\mathcal C\le\F_q^n:
\dim\mathcal C=k,\ \dim\Hull(\mathcal C)=\ell\bigr\}\Bigr|.
\]
This total is also obtained by applying the counting formula of
Gluesing-Luerssen and Ravagnani~\cite{GluesingRavagnani2024}
for finite nondegenerate symmetric bilinear spaces to
$(\F_q^n,\langle\cdot,\cdot\rangle_R)$.
\end{remark}

\begin{example}
Over $\F_2$, take $n=13$ and $D=\{4,6,7,9,11\}$.
Every code of RT type $D$ is a $[13,5]_2$ code with minimum RT
distance $4$. We compute $N_D(\ell)$ for each hull dimension $\ell$.

\begin{enumerate}
\item
The reflection is $\sigma(i)=14-i$. Since
$\sigma(D)=\{3,5,7,8,10\}$, we have
\[
I(D)=D\cap\sigma(D)=\{7\},
\qquad
U=U(D)=\{4,6,9,11\}.
\]
Thus $r=4$, $U^-=\{4,6\}$, and $U^+=\{9,11\}$, so $h=2$.
By \eqref{eq:lambda},
\[
\lambda(D)=37-\frac{5\cdot6}{2}=22,
\qquad
\lambda(U)=30-\frac{4\cdot5}{2}=20.
\]
Theorem~\ref{thm:countreduce} therefore gives
$N_D(\ell)=2^{22-20}N_U(\ell)=4N_U(\ell)$.

\item
Let $G$ be the standard generator matrix of a type-$U$ code.
The reverse Gram matrix 
$M=GJ_{13}G^{\mathsf T}$ has the form
\[
M=
\begin{pmatrix}
0&0&0&*\\
0&0&*&*\\
0&*&*&*\\
*&*&*&*
\end{pmatrix}.
\]
The zeros are forced by $u_i+u_j<14$, and each star can take either
value in $\F_2$, subject to symmetry. Since $n$ is odd, $\eta=S$.
The blocks in Proposition~\ref{prop:MU-rank-count} are
\[
M=
\begin{pmatrix}
O_{2\times2}&X\\
X^{\mathsf T}&Y
\end{pmatrix},
\qquad
X=\begin{pmatrix}0&x_1\\ x_2&x_3\end{pmatrix},
\qquad
Y=\begin{pmatrix}y_1&y_2\\ y_2&y_3\end{pmatrix}
\in\Sym_2(\F_2).
\]
The column heights of $X$ are
$c_1=2-\nu_4(U)=1$ and $c_2=2-\nu_2(U)=2$.
By Lemma~\ref{zero-column-counting}, the numbers of choices of $X$
of ranks $0$, $1$, and $2$, respectively, are
\[
P_0(1,2;2)=1,\qquad
P_1(1,2;2)=2(2-1)+(2^2-1)=5,\qquad
P_2(1,2;2)=2(2-1)^2=2.
\]

\item
For a fixed $X$ of rank $a$, the congruence in the proof of
Proposition~\ref{prop:MU-rank-count} puts $X$ in the form
$\operatorname{diag}(I_a,O_{(2-a)\times(2-a)})$. The corresponding
block $\widetilde Y=QYQ^{\mathsf T}$ ranges over $\Sym_2(\F_2)$.
Write
\[
\widetilde Y=
\begin{pmatrix}
Y_{11}&Y_{12}\\
Y_{12}^{\mathsf T}&Y_{22}
\end{pmatrix},
\qquad
\rank M=2a+\rank Y_{22}.
\]
Here $Y_{11}\in\Sym_a(\F_2)$, $Y_{12}\in\F_2^{a\times(2-a)}$,
and $Y_{22}\in\Sym_{2-a}(\F_2)$ can be chosen independently.
Lemma~\ref{lem:symrank} gives the required rank counts for $Y_{22}$.

\begin{itemize}
\item If $a=0$, then $X=O_{2\times2}$ and $Y_{22}=Y$.
The counts $T_2^S(0)=1$, $T_2^S(1)=3$, and $T_2^S(2)=4$
give the numbers of matrices $M$ of ranks $0$, $1$, and $2$.

\item If $a=1$, then $Y_{11}$, $Y_{12}$, and $Y_{22}$ are
$1\times1$ blocks. There is one choice of $Y_{22}$ of each rank
$0$ and $1$, and the two entries in $Y_{11}$ and $Y_{12}$ are free.
The five choices of $X$ therefore give $5\cdot2^2=20$ matrices
$M$ of rank $2$ and the same number of rank $3$.

\item If $a=2$, then $Y_{22}$ has order zero and
$\rank M=4$. For each of the two choices of $X$, the block
$Y_{11}$ is an arbitrary symmetric $2\times2$ matrix.
This gives $2\cdot2^3=16$ matrices $M$ of rank $4$.
\end{itemize}

Adding the contributions gives
\[
\begin{array}{c|rrrrr}
\rho & 0 & 1 & 2 & 3 & 4\\ \hline
a=0 & 1 & 3 & 4  & 0  & 0\\
a=1 & 0 & 0 & 20 & 20 & 0\\
a=2 & 0 & 0 & 0  & 0  & 16\\ \hline
W_\rho(\cM_U) & 1 & 3 & 24 & 20 & 16
\end{array}
\]

\item
By Lemma~\ref{lem:unpaired-block-dimension},
$f(U)=1+2+d_S(2)=6$.
Proposition~\ref{prop:gram-surj} gives exactly
$2^{\lambda(U)-f(U)}=2^{14}$ type-$U$ codes for each matrix
$M\in\cM_U$. A matrix of rank $\rho$ gives hull dimension
$\ell=4-\rho$. Hence, for $0\le\ell\le4$,
\[
N_U(\ell)=2^{14}W_{4-\ell}(\cM_U),
\qquad
N_D(\ell)=4N_U(\ell).
\]
The resulting counts are
\[
\begin{array}{c|r|r}
\ell & N_U(\ell) & N_D(\ell)\\ \hline
0 & 262\,144 & 1\,048\,576\\
1 & 327\,680 & 1\,310\,720\\
2 & 393\,216 & 1\,572\,864\\
3 & 49\,152  & 196\,608\\
4 & 16\,384  & 65\,536\\
5 & 0        & 0
\end{array}
\]
Their sum in the last column is $2^{22}$, the total number of
codes of RT type $D$.
\end{enumerate}
Direct enumeration of the standard generator matrices for type-$D$
codes using Magma~\cite{BosmaCannonPlayoust1997} gives the same
hull-dimension counts as this example.
\end{example}

\begin{corollary}
\label{cor:rightonly}
Let $D\subseteq[n]$, and put $U=U(D)$, $r=|U|$, and $h=|U^+|$.
The following statements hold.
\begin{enumerate}
\item
If $U^-=\varnothing$, then $r=h$, and
\[
N_D(\ell)
=q^{\lambda(D)-d_\eta(r)}T_r^\eta(r-\ell),
\qquad 0\le\ell\le r.
\]

\item
If $U^+=\varnothing$, then $h=0$ and every type-$D$
code has hull dimension $r=|U|$. In particular,
\[
N_D(r)=q^{\lambda(D)},
\qquad
N_D(\ell)=0\quad(\ell\ne r).
\]
\end{enumerate}
\end{corollary}

Although we have obtained an exact counting formula for each type,
the attainable hull dimensions are not immediately apparent from it.
We therefore give an explicit characterization of the hull spectrum. 

\begin{theorem}
\label{thm:unpaired-spectrum}
Let $D\subseteq[n]$, $|D|=k$, and put
$U=U(D)=\{u_1<\cdots<u_r\}$ and $h=|U^+|$.
Define
\begin{equation*}
\delta(D):=\delta(U)
=
\max\Bigl(
\{0\}\cup
\{i+\nu_{n-u_i}(U)-r:1\le i\le r-h\}
\Bigr).
\end{equation*}
Then
\[
\cH(D)=
\begin{cases}
\{\delta(D),\delta(D)+1,\ldots,r\},&\eta=S,\\
\{\ell:\delta(D)\le\ell\le r,\
\ell\equiv k\pmod2\},&\eta=A.
\end{cases}
\]
In particular,
$
h_{\max}(D)=r$.
\end{theorem}
\begin{proof}
By Proposition~\ref{prop:MU-rank-count}, every $M\in\cM_U$
has the form
\[
M=
\begin{pmatrix}
O_{(r-h)\times(r-h)}&X\\
X^{\mathsf T}&Y
\end{pmatrix}.
\]
Let $\mu(U)$ be the maximum attainable rank of $X$.
For $1\le i\le r-h$, the $i$-th column of
$X^{\mathsf T}$ has its last
$r-\nu_{n-u_i}(U)$ entries free.
Applying Remark~\ref{rem:maximum-rank} to $X^{\mathsf T}$ gives
\[
\begin{aligned}
\mu(U)
&=\min\Bigl(
\{r-h\}\cup
\{2r-h-i-\nu_{n-u_i}(U):1\le i\le r-h\}
\Bigr)\\
&=r-h-\delta(U),
\end{aligned}
\]
and every rank $0,\ldots,\mu(U)$ is attainable.

For each $X$ of rank $a$, equation~\eqref{eq:block-rank}
shows that the attainable ranks of $M$ are precisely
$
2a+b,
$
where $b$ ranges over $0,\ldots,h-a$ when $\eta=S$,
and over the even integers in this interval when $\eta=A$.
For $\eta=S$, the interval for $a$ ends at $h+a$, and the one
for $a+1$ begins at $2a+2\le h+a+1$ when $a<\mu(U)\le h$.
For $\eta=A$, the set for $a$ contains $2a$, and the next set
begins at $2a+2$, so no even rank is skipped between them.
Taking the union over $0\le a\le\mu(U)$ therefore yields
\[
\{\rank M:M\in\cM_U\}
=
\begin{cases}
\{0,1,\ldots,h+\mu(U)\},&\eta=S,\\
\{s:0\le s\le h+\mu(U),\
s\equiv0\pmod2\},&\eta=A.
\end{cases}
\]

By Theorem~\ref{thm:reflectionreduction},
Proposition~\ref{prop:gram-surj}, and
Lemma~\ref{lem:gramcriterion},
\[
\cH(D)=\cH(U)
=\{r-\rank M:M\in\cM_U\}.
\]
Substituting $h+\mu(U)=r-\delta(U)$ gives the asserted
spectrum when $\eta=S$.
When $\eta=A$, $n$ is even and $I(D)$ is a union of
reflection pairs, so $r\equiv k\pmod2$.
Thus the even-rank restriction gives precisely
\[
\cH(D)=
\{\ell:\delta(D)\le\ell\le r,\
\ell\equiv k\pmod2\}.
\]
Finally, $M=O_{r\times r}$ is allowed, so
$h_{\max}(D)=r$.
\end{proof}

\begin{remark}
The parameter $\delta(D)$ in Theorem~3.4 admits the following
equivalent expressions:
\begin{equation}\label{eq:delta-D}
\delta(D)=
\max_{0\leq t\leq n}
\left\{
\nu_t(D)+\nu_{n-t}(D)-k
\right\}.
\end{equation}
Indeed, since $I=\sigma(I)$, we have
\[
\begin{aligned}
m(t)&:=\nu_t(D)+\nu_{n-t}(D)-k=\nu_t(U)+\nu_{n-t}(U)-r.
\end{aligned}
\]
Note that $m(0)=0$, $m(t)=m(n-t)$, and
\[
m(t)-m(t-1)
=\begin{cases}
1, & t\in U, \\
-1, & t\in\sigma(U), \\
0, & \text{otherwise}.
\end{cases}
\]
Thus,  the maximum of $m(t)$ is attained at
$t=0$ or at some $t=u_i\in U$ and thus the equation \eqref{eq:delta-D} holds.
\end{remark}

\begin{corollary}
\label{cor:RT-LCD-existence}
Let $0\le k\le n$.
An $[n,k]_q$ \RTLCD{} code exists if and only if
$q$ is odd, $n$ is odd, or $k$ is even.

Assume that at least one of these conditions holds.
Let $D=\{d_1<\cdots<d_k\}\subseteq[n]$ and put
$U=U(D)=\{u_1<\cdots<u_r\}$.
Then the following statements are equivalent:
\begin{enumerate}
\item
There exists a type-$D$ \RTLCD{} code.

\item
$u_i+u_{r+1-i}>N$ for all $1\le i\le r-h$.

\item
$d_j+d_{k+1-j}\ge N$ for all $1\le j\le k$.
\end{enumerate}
Conditions indexed by an empty set are understood
to hold vacuously.
\end{corollary}

\begin{proof}
By Theorem~\ref{thm:unpaired-spectrum}, a type-$D$ \RTLCD{} code
exists if and only if
\[
\delta(D)=0
\quad\text{and}\quad
(\eta=S\text{ or }k\text{ is even}).
\]
The latter condition is equivalent to
$q$ being odd, $n$ being odd, or $k$ being even.
Thus no $[n,k]_q$ \RTLCD{} code exists when
$q,n$ are even and $k$ is odd.

Assume now that the parity condition holds.
Since $U$ is reflection-unpaired,
$N-u_i\notin U$, and hence
$\nu_{n-u_i}(U)=\nu_{N-u_i}(U)$.
The definition of $\delta(D)$ therefore gives
\[
\begin{aligned}
\delta(D)=0
&\iff
\nu_{N-u_i}(U)\le r-i
&& (1\le i\le r-h)\\
&\iff
N-u_i<u_{r-i+1}
&& (1\le i\le r-h).
\end{aligned}
\]
This proves the equivalence of \textup{(i)} and
\textup{(ii)}.

To relate \textup{(ii)} to \textup{(iii)}, write
$I=I(D)$.
Since
$
D=I\cup U,
$ and 
$\sigma(D)=I\cup\sigma(U),$
we have, for every $0\le t\le n$, $\nu_t(I)=\nu_t(\sigma(I))$ and hence

\[
\nu_t(D)-\nu_t(\sigma(D))
=
\nu_t(U)-\nu_t(\sigma(U)).
\]
Furthermore, since $\sigma(D)=\{N-d_{k}<N-d_{k-1}<\cdots<N-d_1\}$,
we obtain
\[
\begin{aligned}
&d_j\ge N-d_{k+1-j}
\quad(1\le j\le k)\\
&\iff
\nu_t(D)\le\nu_t(\sigma(D))
\quad(0\le t\le n)\\
&\iff
\nu_t(U)\le\nu_t(\sigma(U))
\quad(0\le t\le n)\\
&\iff
u_i\ge N-u_{r+1-i}
\quad(1\le i\le r).
\end{aligned}
\]
Since $U$ is reflection-unpaired, equality
$u_i+u_{r+1-i}=N$ cannot occur.
Moreover, any pair lying entirely in $U^+$ has sum
greater than $N$, so it suffices to check the pairs
containing an element of $U^-$.
These are precisely the conditions in \textup{(ii)}.
Thus \textup{(ii)} and \textup{(iii)} are equivalent.

Finally, take
$
D_0=\{n-k+j:1\le j\le k\}.
$
Its oppositely indexed elements have sum
\[
(n-k+j)+(n-j+1)=2n-k+1\ge N.
\]
Hence \textup{(iii)} holds for $D_0$, proving the
existence of an $[n,k]_q$ \RTLCD{} code whenever the
parity condition holds.
\end{proof}

\begin{corollary}\label{cor:selforth}
Let $D=\{d_1<\cdots<d_k\}\subseteq[n]$.
The class of type-$D$ codes contains a reverse self-orthogonal code if and only if $D\cap\sigma(D)=\varnothing$. In that case the coordinate code generated by $\{\mathbf{e}_{d_i}:d_i\in D\}$ has hull dimension $k$.
\end{corollary}
\begin{proof}
  By Theorem~\ref{thm:reflectionreduction}, if $D\cap \sigma(D)\neq\varnothing$, then every type-$D$ code contains an \RTLCD{} subcode of positive dimension $|I(D)|$. Since every subcode of a reverse self-orthogonal code is reverse self-orthogonal, no type-$D$ code is reverse self-orthogonal. Conversely, if $D\cap \sigma(D)=\varnothing$, then the code generated by $\{\mathbf{e}_{d_i}:d_i\in D\}$ is reverse self-orthogonal and has hull dimension $k$.
\end{proof}

\section{Applications to RT-MDS Codes}
\label{sec:mds-app}

We first show that every admissible hull dimension is realized by an
RT-MDS code, so prescribing the hull dimension does not reduce the
optimal minimum RT distance. We then derive the asymptotic hull
distribution of RT-MDS codes and extend it to
types for which all elements of $U(D)$ lie to the
right of the reflection center.

Throughout this section, hulls are taken with respect to the reverse
inner product. We use $\eta$, $d_\eta(m)$, and $T_m^\eta(s)$ as defined in
Section~\ref{subsec:gram-realization}.

\subsection{Optimal Minimum RT Distance with Prescribed Hull Dimension}
\label{subsec:optimal-rt-hull}

For $1\le k\le n$ and an attainable hull dimension $\ell$, define
\[
\begin{aligned}
d_{\mathrm{RT}}^{\,\ell}(n,k)
:=
\max\bigl\{&
d_{\mathrm{RT}}(\mathcal C):
\mathcal C\le\mathbb F_q^n,\ 
\dim\mathcal C=k,\ 
\dim\Hull(\mathcal C)=\ell
\bigr\}.
\end{aligned}
\]

\begin{theorem}
\label{thm:optimal-prescribed-hull}
Let $1\le k\le n$ and
$
0\le\ell\le\min\{k,n-k\},
$
with $\ell\equiv k\pmod2$ when both $q$ and $n$ are even.
Then
\begin{equation*}
d_{\mathrm{RT}}^{\,\ell}(n,k)=n-k+1.
\end{equation*}
\end{theorem}

\begin{proof}
If $\mathcal C$ has type $D=\{d_1<\cdots<d_k\}$, then
$
d_{\mathrm{RT}}(\mathcal C)=d_1\le n-k+1.
$
Equality holds exactly for the RT-MDS type
$
D_{\mathrm{MDS}}=\{n-k+1,\ldots,n\}.
$
Its unpaired part is
\[
U(D_{\mathrm{MDS}})
=
\{\max\{k,n-k\}+1,\ldots,n\},
\qquad
r:=|U(D_{\mathrm{MDS}})|=\min\{k,n-k\}.
\]
Thus $U(D_{\mathrm{MDS}})^-=\varnothing$ and $\delta(D_{\mathrm{MDS}})=0$.
By Theorem~\ref{thm:unpaired-spectrum}, this type realizes every hull
dimension from $0$ to $r$ when $\eta=S$, and exactly those with
$\ell\equiv k\pmod2$ when $\eta=A$.
Hence an RT-MDS code attains the upper bound for every stated $\ell$.
\end{proof}
\begin{remark}\label{rem:mds-hull-attainability}
For every $[n,k]_q$ linear code $\mathcal C$, we have
\[
0\le \dim\Hull(\mathcal C)\le \min\{k,n-k\}.
\]
Moreover, when both $q$ and $n$ are even, the reverse
Gram matrix $GJ_nG^{\mathsf T}$ of a generator matrix $G$
is alternating. Its rank is therefore even, so
\[
\dim\Hull(\mathcal C)
=k-\rank(GJ_nG^{\mathsf T})
\equiv k\pmod2.
\]
Thus the conditions on $\ell$ in
Theorem~\ref{thm:optimal-prescribed-hull} are necessary
for the existence of an $[n,k]_q$ code with hull
dimension $\ell$.
The theorem shows that whenever such a code exists,
there is an RT-MDS code with the same parameters
and hull dimension.
\end{remark}

For $1\le k\le n$, put $D_k^n=\{n-k+1,\ldots,n\}$.
Table~\ref{tab:binary-rt-mds-hulls} lists the exact counts
$N_{D_k^n}(\ell)$ of binary RT-MDS codes of type $D_k^n$ with
reverse-hull dimension $\ell$ for $1\le n\le10$ and $k\ge n/2$.
The last column gives the total number $2^{k(n-k)}$ of codes
of each type. All counts agree with those obtained by direct
enumeration in Magma~\cite{BosmaCannonPlayoust1997}.

Note that the reverse dual of a code of type $D_k^n$ has
type $D_{n-k}^n$. Since taking the reverse dual preserves
the hull dimension, we have
\[
N_{D_k^n}(\ell)=N_{D_{n-k}^n}(\ell).
\]
Therefore, the distributions for $k<n/2$ are omitted.

\begin{table}[p]
\centering
\caption{Exact numbers $N_{D_k^n}(\ell)$ of binary RT-MDS codes
with prescribed RT type $D_k^n$ and reverse-hull dimension $\ell$,
for $1\le n\le10$ and $\lceil n/2\rceil\le k\le n$.}
\label{tab:binary-rt-mds-hulls}
\footnotesize
\setlength{\tabcolsep}{7pt}
\setlength{\aboverulesep}{1pt}
\setlength{\belowrulesep}{1pt}
\renewcommand{\arraystretch}{0.90}
\begin{tabular}{@{}c*{7}{r}@{}}
\toprule
 & \multicolumn{6}{c}{Hull dimension $\ell$} & \\
\cmidrule(l){2-7}
RT type & $0$ & $1$ & $2$ & $3$ & $4$ & $5$ & Total\\
\midrule
$D_{1}^{1}$ & $1$ & $0$ & $0$ & $0$ & $0$ & $0$ & $1$\\
\midrule
$D_{1}^{2}$ & $0$ & $2$ & $0$ & $0$ & $0$ & $0$ & $2$\\
$D_{2}^{2}$ & $1$ & $0$ & $0$ & $0$ & $0$ & $0$ & $1$\\
\midrule
$D_{2}^{3}$ & $2$ & $2$ & $0$ & $0$ & $0$ & $0$ & $4$\\
$D_{3}^{3}$ & $1$ & $0$ & $0$ & $0$ & $0$ & $0$ & $1$\\
\midrule
$D_{2}^{4}$ & $8$ & $0$ & $8$ & $0$ & $0$ & $0$ & $16$\\
$D_{3}^{4}$ & $0$ & $8$ & $0$ & $0$ & $0$ & $0$ & $8$\\
$D_{4}^{4}$ & $1$ & $0$ & $0$ & $0$ & $0$ & $0$ & $1$\\
\midrule
$D_{3}^{5}$ & $32$ & $24$ & $8$ & $0$ & $0$ & $0$ & $64$\\
$D_{4}^{5}$ & $8$ & $8$ & $0$ & $0$ & $0$ & $0$ & $16$\\
$D_{5}^{5}$ & $1$ & $0$ & $0$ & $0$ & $0$ & $0$ & $1$\\
\midrule
$D_{3}^{6}$ & $0$ & $448$ & $0$ & $64$ & $0$ & $0$ & $512$\\
$D_{4}^{6}$ & $128$ & $0$ & $128$ & $0$ & $0$ & $0$ & $256$\\
$D_{5}^{6}$ & $0$ & $32$ & $0$ & $0$ & $0$ & $0$ & $32$\\
$D_{6}^{6}$ & $1$ & $0$ & $0$ & $0$ & $0$ & $0$ & $1$\\
\midrule
$D_{4}^{7}$ & $1\,792$ & $1\,792$ & $448$ & $64$ & $0$ & $0$ & $4\,096$\\
$D_{5}^{7}$ & $512$ & $384$ & $128$ & $0$ & $0$ & $0$ & $1\,024$\\
$D_{6}^{7}$ & $32$ & $32$ & $0$ & $0$ & $0$ & $0$ & $64$\\
$D_{7}^{7}$ & $1$ & $0$ & $0$ & $0$ & $0$ & $0$ & $1$\\
\midrule
$D_{4}^{8}$ & $28\,672$ & $0$ & $35\,840$ & $0$ & $1\,024$ & $0$ & $65\,536$\\
$D_{5}^{8}$ & $0$ & $28\,672$ & $0$ & $4\,096$ & $0$ & $0$ & $32\,768$\\
$D_{6}^{8}$ & $2\,048$ & $0$ & $2\,048$ & $0$ & $0$ & $0$ & $4\,096$\\
$D_{7}^{8}$ & $0$ & $128$ & $0$ & $0$ & $0$ & $0$ & $128$\\
$D_{8}^{8}$ & $1$ & $0$ & $0$ & $0$ & $0$ & $0$ & $1$\\
\midrule
$D_{5}^{9}$ & $458\,752$ & $430\,080$ & $143\,360$ & $15\,360$ & $1\,024$ & $0$ & $1\,048\,576$\\
$D_{6}^{9}$ & $114\,688$ & $114\,688$ & $28\,672$ & $4\,096$ & $0$ & $0$ & $262\,144$\\
$D_{7}^{9}$ & $8\,192$ & $6\,144$ & $2\,048$ & $0$ & $0$ & $0$ & $16\,384$\\
$D_{8}^{9}$ & $128$ & $128$ & $0$ & $0$ & $0$ & $0$ & $256$\\
$D_{9}^{9}$ & $1$ & $0$ & $0$ & $0$ & $0$ & $0$ & $1$\\
\midrule
$D_{5}^{10}$ & $0$ & $28\,442\,624$ & $0$ & $5\,079\,040$ & $0$ & $32\,768$ & $33\,554\,432$\\
$D_{6}^{10}$ & $7\,340\,032$ & $0$ & $9\,175\,040$ & $0$ & $262\,144$ & $0$ & $16\,777\,216$\\
$D_{7}^{10}$ & $0$ & $1\,835\,008$ & $0$ & $262\,144$ & $0$ & $0$ & $2\,097\,152$\\
$D_{8}^{10}$ & $32\,768$ & $0$ & $32\,768$ & $0$ & $0$ & $0$ & $65\,536$\\
$D_{9}^{10}$ & $0$ & $512$ & $0$ & $0$ & $0$ & $0$ & $512$\\
$D_{10}^{10}$ & $1$ & $0$ & $0$ & $0$ & $0$ & $0$ & $1$\\
\bottomrule
\end{tabular}
\end{table}

\subsection{Asymptotic Hull Distributions}
\label{subsec:rightonly-asymptotics}
The preceding results give exact hull counts for each RT type $D$.
Since there are $q^{\lambda(D)}$ codes of type $D$,
the ratio $\frac{N_D(\ell)}{q^{\lambda(D)}}$ is the proportion
of such codes with hull dimension $\ell$.

Every $[n,k]_q$ RT-MDS code $\mathcal C$ has minimum
RT distance $d_{\mathrm{RT}}(\mathcal C)=n-k+1$, so
\[
\Type(\mathcal C)=D_{\mathrm{MDS}}:=\{n-k+1,\ldots,n\}.
\]

For $m\ge0$, put
\begin{equation*}
g_{q,m}:=\prod_{i=1}^{m}(1-q^{-i}),
\qquad
g_{q,0}:=1,
\qquad
g_{q,\infty}:=\prod_{i=1}^{\infty}(1-q^{-i}).
\end{equation*}
Consequently,
\begin{equation}\label{eq:prod}
\prod_{i=1}^{m}(q^i-1)
=\left(\prod_{i=1}^{m}q^i\right)
\left(\prod_{i=1}^{m}(1-q^{-i})\right)
=q^{d_S(m)}g_{q,m}.
\end{equation}

   We first consider RT-MDS codes. The following theorem gives
their limiting hull distributions as both the dimension
and codimension tend to infinity.
\begin{theorem}\label{thm:mdsasymp}
Fix a prime power $q$ and an integer $\ell\ge0$.
Let $(n_\nu,k_\nu)$ satisfy
$k_\nu\to\infty$ and $n_\nu-k_\nu\to\infty$, and put
\[
D_\nu=\{n_\nu-k_\nu+1,\ldots,n_\nu\}.
\]
\begin{enumerate}
\item
If $q$ is odd, or if $n_\nu$ is odd for all sufficiently large $\nu$, then
\begin{equation*}
\lim_{\nu\to\infty}
\frac{N_{D_\nu}(\ell)}{q^{\lambda(D_\nu)}}
=
q^{-\frac{\ell(\ell+1)}2}
\cdot
\frac{g_{q,\infty}}
{g_{q^2,\infty}\,g_{q,\ell}}.
\end{equation*}

\item
If $q$ is even and $n_\nu$ is even for all sufficiently large $\nu$,
then $N_{D_\nu}(\ell)=0$ for every sufficiently large $\nu$
with $k_\nu-\ell$ odd.
Along any infinite subsequence on which $k_\nu-\ell$ is even,
\begin{equation*}
\lim_{\substack{\nu\to\infty\\
k_\nu-\ell\text{ even}}}
\frac{N_{D_\nu}(\ell)}{q^{\lambda(D_\nu)}}
=
q^{-\frac{\ell(\ell-1)}2}
\cdot
\frac{g_{q,\infty}}
{g_{q^2,\infty}\,g_{q,\ell}}.
\end{equation*}
\end{enumerate}
\end{theorem}

\begin{proof}
It is immediate that
\[
U(D_\nu)=U(D_\nu)^+
=\{\max\{k_\nu,n_\nu-k_\nu\}+1,\ldots,n_\nu\}.
\]
Put
\[
r=r_\nu
=|U(D_\nu)|=|U(D_\nu)^+|
=\min\{k_\nu,n_\nu-k_\nu\},
\]
and let $s=r-\ell$.
Then $r,s\to\infty$, and in particular $s\ge0$
for all sufficiently large $\nu$.
Since $U(D_\nu)^-=\varnothing$,
Corollary~\ref{cor:rightonly} gives
\[
N_{D_\nu}(\ell)
=q^{\lambda(D_\nu)-d_\eta(r)}T_r^\eta(s).
\]
Moreover, by \eqref{eq:prod},
\[
\begin{aligned}
\prod_{i=0}^{s-1}(q^{r-i}-1)
&=\frac{\prod_{i=1}^{r}(q^i-1)}
{\prod_{i=1}^{\ell}(q^i-1)}\\
&=q^{d_S(r)-d_S(\ell)}
\cdot\frac{g_{q,r}}{g_{q,\ell}}.
\end{aligned}
\]

\begin{enumerate}
\item
Here $\eta=S$.
By Lemma~\ref{lem:symrank},
\[
\begin{aligned}
T_r^S(s)
&=\left(
\prod_{i=1}^{\lfloor s/2\rfloor}
\frac{q^{2i}}{q^{2i}-1}
\right)
\left(
\prod_{i=0}^{s-1}(q^{r-i}-1)
\right)\\
&=\frac{q^{d_S(r)-d_S(\ell)}}{g_{q^2,\lfloor s/2\rfloor}}
\cdot\frac{g_{q,r}}{g_{q,\ell}}.
\end{aligned}
\]
Therefore,
\[
\begin{aligned}
\lim_{\nu\to\infty}
\frac{N_{D_\nu}(\ell)}{q^{\lambda(D_\nu)}}
&=\lim_{\nu\to\infty}q^{-d_S(r)}T_r^S(s)\\
&=q^{-d_S(\ell)}
\lim_{\nu\to\infty}
\frac{g_{q,r}}
{g_{q,\ell}\,g_{q^2,\lfloor s/2\rfloor}}\\
&=q^{-\frac{\ell(\ell+1)}2}
\cdot
\frac{g_{q,\infty}}
{g_{q^2,\infty}\,g_{q,\ell}}.
\end{aligned}
\]

\item
Here $\eta=A$.
Since $n_\nu$ is even for all sufficiently large $\nu$,
we have $r_\nu\equiv k_\nu\pmod2$ for such $\nu$.
Thus, when $k_\nu-\ell$ is odd, $s$ is odd,
and Lemma~\ref{lem:altrank} gives
$T_r^A(s)=0$, hence $N_{D_\nu}(\ell)=0$.

When $k_\nu-\ell$ is even, $s$ is even.
By Lemma~\ref{lem:altrank},
\[
\begin{aligned}
T_r^A(s)
&=
\left(
\prod_{i=1}^{s/2}
\frac{q^{2i-2}}{q^{2i}-1}
\right)
\left(
\prod_{i=0}^{s-1}(q^{r-i}-1)
\right)\\
&=
\frac{q^{-s}}{g_{q^2,s/2}}
\cdot q^{d_S(r)-d_S(\ell)}
\cdot\frac{g_{q,r}}{g_{q,\ell}}\\
&=
\frac{q^{d_A(r)-d_A(\ell)}}{g_{q^2,s/2}}
\cdot\frac{g_{q,r}}{g_{q,\ell}},
\end{aligned}
\]
where the last equality follows from
\[
d_S(r)-d_S(\ell)-s=d_A(r)-d_A(\ell).
\]
Therefore, along any infinite subsequence on which
$k_\nu-\ell$ is even,
\[
\begin{aligned}
\lim_{\substack{\nu\to\infty\\
k_\nu-\ell\text{ even}}}
\frac{N_{D_\nu}(\ell)}{q^{\lambda(D_\nu)}}
&=
\lim_{\substack{\nu\to\infty\\
k_\nu-\ell\text{ even}}}
q^{-d_A(r)}T_r^A(s)\\
&=
q^{-d_A(\ell)}
\lim_{\substack{\nu\to\infty\\
k_\nu-\ell\text{ even}}}
\frac{g_{q,r}}
{g_{q,\ell}\,g_{q^2,s/2}}\\
&=
q^{-\frac{\ell(\ell-1)}2}
\cdot
\frac{g_{q,\infty}}
{g_{q^2,\infty}\,g_{q,\ell}}.
\end{aligned}
\]
\end{enumerate}
\end{proof}

The same limits extend to every sequence of types
for which all elements of $U(D)$ lie to the right
of the reflection center.
\begin{corollary}\label{cor:rightonly-asymptotics}
Fix a prime power $q$ and an integer $\ell\ge0$.
Let $D_\nu\subseteq[n_\nu]$, put
$k_\nu=|D_\nu|$ and $r_\nu=|U(D_\nu)|$, and assume
\[
U(D_\nu)^-=\varnothing,
\qquad
r_\nu\to\infty.
\]
\begin{enumerate}
\item
If $q$ is odd or $n_\nu$ is odd for all sufficiently large $\nu$, then
\[
\lim_{\nu\to\infty}
\frac{N_{D_\nu}(\ell)}{q^{\lambda(D_\nu)}}
=
q^{-\frac{\ell(\ell+1)}2}
\cdot
\frac{g_{q,\infty}}
{g_{q^2,\infty}\,g_{q,\ell}}.
\]

\item
If $q$ is even and $n_\nu$ is even for all sufficiently large $\nu$,
then $N_{D_\nu}(\ell)=0$ for every sufficiently large $\nu$
with $k_\nu-\ell$ odd.
Along any infinite subsequence on which $k_\nu-\ell$ is even,
\[
\lim_{\substack{\nu\to\infty\\
k_\nu-\ell\text{ even}}}
\frac{N_{D_\nu}(\ell)}{q^{\lambda(D_\nu)}}
=
q^{-\frac{\ell(\ell-1)}2}
\cdot
\frac{g_{q,\infty}}
{g_{q^2,\infty}\,g_{q,\ell}}.
\]
\end{enumerate}
\end{corollary}

\begin{proof}
By Corollary~\ref{cor:rightonly},
\[
\frac{N_{D_\nu}(\ell)}{q^{\lambda(D_\nu)}}
=
q^{-d_\eta(r_\nu)}
T_{r_\nu}^\eta(r_\nu-\ell).
\]
In \textup{(ii)}, for all sufficiently large $\nu$, the
reflection-stable part $I(D_\nu)$ consists of reflection pairs, so
$r_\nu\equiv k_\nu\pmod2$.
Since $r_\nu\to\infty$, the asserted limits and
parity condition follow from the calculations
in the proof of Theorem~\ref{thm:mdsasymp}.
\end{proof}
\begin{remark}
For each $\nu$, there are $q^{\lambda(D_\nu)}$ linear codes of
RT type $D_\nu$, of which $N_{D_\nu}(\ell)$ have reverse hull
dimension $\ell$. Thus
$N_{D_\nu}(\ell)/q^{\lambda(D_\nu)}$ is the proportion of codes
with reverse hull dimension $\ell$ among all codes of type $D_\nu$.
For each fixed $\ell$, Theorem~\ref{thm:mdsasymp} and
Corollary~\ref{cor:rightonly-asymptotics} give the limit of this
proportion as the code length $n_\nu$ tends to infinity, under
the stated growth and parity conditions.
\end{remark}

\section{Conclusion}\label{sec:conclusion}

In this paper, we have determined the complete reverse-hull
spectrum and exact hull distribution for every RT type.
By reflection reduction, the hull problem for an arbitrary
type $D$ is reduced to its reflection-unpaired part $U(D)$.
Combining this reduction with the uniform realization of
admissible reverse Gram matrices, we obtain an explicit
mass formula for $N_D(\ell)$.
These results completely characterize the hull variation
under RT equivalence and provide a construction
of codes with every attainable hull dimension.

As an application, we determine the exact hull distribution
of RT-MDS codes and prove that every hull dimension
attainable by an $[n,k]_q$ linear code can also be
realized by an RT-MDS code. Consequently,
\[
d_{\mathrm{RT}}^{\,\ell}(n,k)=n-k+1
\]
for every attainable $\ell$.
We further establish the asymptotic hull distributions
of RT-MDS codes as both the dimension and codimension
tend to infinity, and extend these results to certain
sequences of RT types.

A natural direction for future research is to study the
asymptotic hull distributions for more general sequences
of RT types. Another direction is to extend the present
approach to multi-chain NRT and hierarchical poset metrics.

\noindent\textbf{Acknowledgements.}
This work was supported by the National Natural Science Foundation of China
(Grant Nos. 12441102 and 12271199).

\end{document}